\documentclass[10pt, twocolumn, comsoc]{IEEEtran}

\usepackage{graphicx,epsfig}
\usepackage[noadjust]{cite}
\usepackage{mcite}
\usepackage{amsfonts,helvet}
\usepackage{fancyhdr}
\usepackage{threeparttable}
\usepackage{epsf,epsfig}
\usepackage{amsthm}
\usepackage{amsmath}
\usepackage{siunitx}
\usepackage{amssymb}
\usepackage{stfloats}

\usepackage{booktabs} 

\usepackage[colorlinks=true, linkcolor=blue]{hyperref}

\usepackage{dsfont}
\usepackage{subfigure}
\usepackage{color}
\usepackage{enumerate}
\usepackage{gensymb}
\usepackage{cancel}
\usepackage{lipsum}
\usepackage{mathtools}
    
\usepackage{cuted}
\usepackage{bbm}

\usepackage[linesnumbered,ruled]{algorithm2e}

\newtheorem{remark}{Remark}

\usepackage{eucal}

\usepackage{bm}

\begin{document}

\title{Two-Stage Algorithm for Grating Lobe Mitigation with Movable Array Architecture}

\author{Hyunsoo~Lee, Chan-Byoung Chae and Jeonghun~Park
\thanks{
This work was supported by Institute of Information \& communications Technology Planning \& Evaluation (IITP) grant funded by the Korea government(MSIT) (No. RS-2024-00397216, Development of the Upper-mid Band Extreme massive MIMO(E-MIMO)). 
}
\thanks{
H. Lee and J. Park are with the School of Electrical and Electronic Engineering, Yonsei University, Seoul 03722, South Korea (e-mail: hyunslee@yonsei.ac.kr; jhpark@yonsei.ac.kr). C.-B. Chae is with the School of Integrated Technology, Yonsei University, Seoul 03722, South Korea (e-mail: cbchae@yonsei.ac.kr).
}
}

\maketitle \setcounter{page}{1} 
\begin{abstract} 
Sparse antenna arrays provide large apertures and narrow beamwidths with fewer antenna elements, but suffer from grating lobes (GLs) when inter-element spacing exceeds half a wavelength.
Since the steering vectors of the GL and desired directions become collinear in uniform sparse arrays, conventional digital beamforming alone cannot suppress GLs without degrading the main beam.
To address this, we propose a two-stage GL mitigation framework using movable subarray architectures.
First, the subarray positions are optimized to break the spatial periodicity and minimize aggregate sidelobe power. Three architectures are considered: rotating, sliding, and elevating subarrays.
Second, with the optimized array geometry fixed, beamforming weights are optimized via convex optimization to minimize peak sidelobe power.
Numerical results demonstrate effective GL suppression in sparse planar arrays under practical motion constraints.
Rotating subarrays achieve the strongest peak sidelobe level reduction with the smallest target-direction gain loss, while sliding subarrays provide intermediate performance. Elevating subarrays preserve a narrower elevation beamwidth, although their sidelobe suppression degrades in certain elevation ranges.
These results show that movable subarray architectures offer an effective and practical approach for GL mitigation in sparse array systems.
\end{abstract}

\section{Introduction}

Large-aperture antenna arrays are essential in modern wireless systems to achieve high spatial resolution and beamforming gain.
According to the Rayleigh criterion, the angular resolution of an array is inversely proportional to its physical aperture, making a large aperture indispensable for applications requiring narrow beamwidths---such as satellite communications subject to strict power flux density (PFD) masks~\cite{ITU_RR_Art21}, radar target discrimination, and millimeter-wave cellular systems with highly directional links.
However, populating a large aperture with a fully dense array at half-wavelength ($\lambda/2$) spacing demands a prohibitive number of radio frequency (RF) chains, driving up cost, power consumption, and system complexity.
Sparse arrays, in which a limited number of elements are distributed over an expanded aperture with inter-element spacing exceeding $\lambda/2$, offer a practical alternative by decoupling the aperture size from the hardware count.

While sparse arrays successfully secure the desired beamwidth with manageable hardware complexity, they fundamentally alter the electromagnetic characteristics of the array.
Specifically, when the element spacing exceeds the Nyquist limit ($\lambda/2$), the array factor undergoes spatial aliasing: periodic replicas of the main beam, termed {grating lobes} (GLs), can migrate from the invisible region into the visible region of propagation \cite{Balanis2016, Mailloux2005}.
Unlike minor sidelobes whose magnitudes diminish with increasing array size, GLs possess a magnitude identical to the main beam, creating severe spatial ambiguity. 
The consequences are twofold.
First, a significant portion of the radiated power is wasted in unintended directions, directly degrading the effective isotropic radiated power (EIRP) and the link budget. 
Second, the uncontrolled high-power radiation in GL directions can cause harmful interference to co-channel systems, violate regulatory emission masks, and create security vulnerabilities by establishing unintended high-gain channels toward potential eavesdroppers.
 
A fundamental difficulty in mitigating GLs is that {conventional digital beamforming is entirely ineffective}. In a uniform sparse array, the steering vectors at the main-beam and GL directions are identical, so no linear spatial filter, including zero-forcing (ZF) and minimum variance distortionless response (MVDR), can attenuate a GL without equally attenuating the main beam \cite{VanTrees2002} (see also Section \ref{subsec:gl}). 
This makes GL suppression require breaking the spatial periodicity of the array geometry. 
In this paper, we leverage movable antenna arrays to dynamically reconfigure the element positions \cite{Zhu2024_MA_Magazine}, thereby destroying the periodicity that gives rise to GLs, and subsequently optimize the beamforming weights to further suppress residual sidelobes.

\subsection{Related Works}
In the literature, GL mitigation has been studied extensively, and existing approaches can be broadly categorized into {fixed non-uniform geometries} and {reconfigurable architectures}. 

\subsubsection{Non-uniform sparse array design}
The most classical remedy for GLs is to abandon the uniform grid and adopt a non-uniform element placement that disrupts the spatial periodicity. Early work on density-tapered arrays \cite{Skolnik1964} established the statistical framework for thinning, where elements on a regular lattice are selectively deactivated to approximate a desired aperture illumination. Later, \cite{Haupt1994} demonstrated that genetic algorithms (GAs) can systematically optimize the thinning pattern to minimize the peak sidelobe level (PSLL), achieving results far superior to purely statistical methods. 
More structured approaches include minimum redundancy arrays (MRA)~\cite{Moffet1968_MRA} and minimum hole arrays (MHA), which optimize element positions to maximize the number of distinct inter-element spacings. More recently, nested arrays \cite{Pal2010_NestedArray} and co-prime arrays \cite{Vaidyanathan2011_Coprime} have been proposed as systematic sparse geometries that exploit the difference co-array structure, significantly advancing the theoretical understanding of sparse array design. 
In a different direction, optimization-based aperiodic synthesis directly searches over continuous element positions to minimize the PSLL. Genetic algorithms \cite{Yan1997_GA_Array, Haupt1994}, simulated annealing \cite{Murino1996_SA_Array}, particle swarm optimization \cite{Boeringer2004_PSO_GA}, and compressive sensing \cite{Oliveri2011_CS_Array} have all been applied to this end; a comprehensive survey can be found in \cite{Wu2024_SparseReview}.





Despite their effectiveness, all the above approaches rely on a fixed array geometry. A static element arrangement optimized for one steering angle cannot guarantee GL suppression across all scanning directions, since the optimal positions depend on the beam direction. This limitation motivates the need for a reconfigurable array geometry that can adapt to varying steering requirements.


\subsubsection{Movable and fluid antenna systems}

To overcome the limitation of fixed-geometry arrays, flexible antenna positioning has recently emerged as a promising paradigm, with two representative architectures: \emph{movable antennas} (MA) \cite{Zhu2024_MA_Magazine, Zhu2024_MA_Modeling} and \emph{fluid antenna systems} (FAS) \cite{Wong2021_FAS, Wong2023_FAS_MAC}. Both allow antenna elements to dynamically adjust their physical positions within a bounded region, but they differ in their physical realization. MA systems employ electromechanical actuators (e.g., stepper motors on sliding rails) to physically relocate conventional radiating elements in a continuous region \cite{Zhu2024_MA_Architectures}. FAS, on the other hand, relies on reconfigurable radiating structures, such as liquid-metal or pixel-based antennas, that can electronically switch among a dense set of predefined ports without mechanical motion \cite{Wong2021_FAS}.

From a signal processing standpoint, both paradigms introduce positional degrees of freedom that complement traditional beamforming weight optimization. The MA framework has been applied to multiple-input multiple-output (MIMO) capacity enhancement \cite{Ma2024_MA_MIMO}, multiuser communication \cite{Zhu2024_MA_Multiuser}, physical-layer security \cite{Hu2024_MA_Security}, and interference management \cite{Zhu2023_MA_NullSteering}. Subarray-level MA architectures have also been proposed to reduce mechanical complexity while retaining meaningful reconfigurability \cite{Zhu2024_MA_Architectures, Zhu2025_CLMA}. On the FAS side, capacity analysis under spatially correlated ports \cite{Wong2021_FAS}, multiple access protocols \cite{Wong2023_FAS_MAC}, and integration with MIMO and non-orthogonal multiple access (NOMA) have been investigated.

Despite this growing body of work, existing studies on both MA and FAS have focused primarily on exploiting positional degrees of freedom to improve signal-level metrics such as SNR, rate, and secrecy capacity, mainly by reshaping the effective channel.
In contrast, the potential of flexible antenna positioning to mitigate structural radiation artifacts, particularly grating lobes (GLs) arising from sparse array deployments, has received relatively limited attention.
Motivated by this, we investigate subarray-level movable architectures for GL mitigation.

\subsubsection{Beamforming-based sidelobe control}
As mentioned above, digital beamforming alone cannot suppress GLs in a uniform sparse array. Nevertheless, sidelobe control via weight optimization for a given array geometry is closely related to this paper, therefore we briefly review the related works here.

For general array configurations, convex optimization has become the dominant framework for sidelobe control. \cite{Lebret1997} showed that PSLL minimization can be formulated as a second-order cone program (SOCP) with guaranteed global optimality. 
This has since been extended to semidefinite programming (SDP) to handle power pattern constraints and robustness against array uncertainties \cite{Wang2003_SDP}, and more recently to incorporate practical constraints such as steering vector mismatch \cite{Liu2003_SOCP_Beamforming}, peak-to-average power ratio \cite{Zhang2023_RobustSOCP}, and phase-only control via semidefinite relaxation and alternating direction method of multipliers (ADMM) \cite{Wang2024_PhaseOnly_ADMM}. While these methods are effective at suppressing conventional sidelobes, they cannot suppress GLs when the array geometry is uniformly sparse due to the steering vector collinearity. 


\subsection{Contributions}
 
In this paper, we propose a two-stage optimization framework for GL mitigation in sparse arrays equipped with movable subarrays. The key insight is that GL suppression requires two fundamentally different interventions: (i) breaking the spatial periodicity of the array to destroy the steering vector collinearity, and (ii) optimizing the beamforming weights to further suppress the residual GLs and sidelobes given the modified geometry. 
We decouple these two tasks into sequential stages, yielding a tractable and modular design. The specific contributions are summarized as follows.

\begin{itemize}
\item \textbf{Two-stage framework.} We propose a two-stage algorithm that decouples array position optimization (Stage~1) from beamforming weight optimization (Stage~2). In Stage~1, subarray positions are adjusted to minimize the aggregate sidelobe power using a GA, where the aggregate power provides informative fitness evaluations by capturing variations across the entire sidelobe region rather than only the peak sidelobe. 
In Stage~2, with the optimized geometry fixed, the beamforming weights are designed to directly minimize the PSLL via a convex program. This decomposition converts an intractable joint optimization over positions and weights into two manageable subproblems, each admitting well-established solvers.

\item \textbf{Practical movable subarray architectures.} Rather than assuming fully independent per-element motion, we consider three structured subarray architectures that balance geometric reconfigurability against implementation complexity: (i)~{rotating subarrays}, where each tile rotates in-plane about its center; (ii)~{sliding subarrays}, where each tile translates within the aperture plane; and (iii)~{elevating subarrays}, where each tile moves along the out-of-plane direction. Each architecture is parameterized by a small number of control variables per subarray, and we formulate the corresponding optimization problems with explicit feasibility constraints that reflect practical mechanical limitations such as collision avoidance and maximum displacement bounds.

\item \textbf{Comparative design guidelines.} We provide a systematic comparison of the three subarray architectures in terms of PSLL suppression, target-direction level relative to the matched-filter reference under equal total transmit power, and beamwidth preservation. Our results reveal that each architecture offers a distinct trade-off: rotation achieves the strongest PSLL reduction with a moderate target-direction gain loss, elevation provides additional phase diversity that can yield a narrower elevation beamwidth through controlled nonplanarity while exhibiting a larger target-to-peak level offset, and sliding offers moderate performance with a different beamwidth trade-off. These findings serve as practical design guidelines for selecting the appropriate architecture based on platform constraints.

\end{itemize}

The remainder of this paper is organized as follows. Section~II presents the system model including the array geometry and the beampattern formulation. Section~III analyzes the GL phenomenon in sparse arrays and establishes the impossibility of beamforming-based suppression. Section~IV details the proposed two-stage optimization framework. Section~V provides numerical results, and Section~VI concludes the paper.

\section{System Model}




We consider an antenna array consisting of $N$ transmit elements. This section details the system model adopted in this work, including the antenna array geometry and the beampattern formulation. Throughout this paper, $\lambda$ denotes the carrier wavelength.

\subsection{Antenna Array Geometry}
Let $\mathbf{p}_n \in \mathbb{R}^{3 \times 1}$ denote the position vector of the $n$-th antenna element in the three-dimensional Cartesian coordinate system. The position of the $n$-th element is defined as:
\begin{align}
    \mathbf{p}_n = [x_n, y_n, z_n]^{\mathsf{T}}, \quad \forall n \in \{1, \dots, N\},
\end{align}
where $x_n$, $y_n$ and $z_n$ represent the Cartesian coordinates, respectively. 
The set of positions is given as $\mathbf{P} = [\mathbf{p}_1, \dots, \mathbf{p}_N]$. 

The antenna elements are distributed within a bounded physical aperture denoted by $\Omega \subset \mathbb{R}^3$, such that $\mathbf{p}_n \in \Omega$ for all $n$. As a baseline configuration, if the elements are arranged on a regular grid such that the Euclidean distance between adjacent antennas is constant (i.e., fixed spacing $d$) while lying on the $x$-$y$ plane, the geometry constitutes a conventional uniform planar array (UPA). 


In this work, we consider a movable-array configuration in which the antenna positions are not restricted to a fixed lattice. Instead, each element is allowed to move only within a prescribed feasible region $\Omega_n \subseteq \Omega$, i.e., $\mathbf{p}_n \in \Omega_n$ for all $n$. 
Such constraints capture practical limitations (e.g., mounting rails, mechanical tolerances, or exclusion zones) while still providing additional spatial degrees of freedom compared to conventional fixed arrays. 

\subsection{Array Factor Model}
We assume the array transmits a signal towards a target direction specified by the elevation angle $\theta \in [0, \pi/2]$ measured from the positive $z$-axis, and the azimuth angle $\phi \in [0, 2\pi)$. The unit direction vector $\mathbf{u}(\theta, \phi) \in \mathbb{R}^{3 \times 1}$ pointing toward $(u, v)$ is given by:
\begin{align}
    \mathbf{u}(\theta, \phi) = [\sin\theta \cos\phi, \sin\theta \sin\phi, \cos\theta]^{\mathsf{T}}.
\end{align}
For a given carrier wavelength $\lambda$, the steering vector (or array response vector), denoted by $\mathbf{a}(\theta, \phi, \mathbf{P}) \in \mathbb{C}^{N \times 1}$, is determined by both the direction of departure and the antenna positions ${\bf{P}}$, namely 
\begin{align}
    \mathbf{a}(\theta, \phi, \mathbf{P}) = \left[ e^{j \frac{2\pi}{\lambda} \mathbf{u}(\theta, \phi)^{\sf T} \mathbf{p}_1}, \dots, e^{j \frac{2\pi}{\lambda} \mathbf{u}(\theta, \phi)^{\sf T} \mathbf{p}_N} \right]^{\mathsf{T}}.
    \label{eq:steering_vector}
\end{align}

Now let $\mathbf{w} \in \mathbb{C}^{N \times 1}$ denote the beamforming weight vector. Based on the three-dimensional phased-array model in \cite{zao2009three}, the resulting array factor (AF) is given by: 
\begin{align}
    \text{AF}(\theta, \phi | \mathbf{w}, \mathbf{P}) &= \mathbf{w}^{\mathsf{H}} \mathbf{a}(\theta, \phi, \mathbf{P}) \nonumber \\
    &= \sum_{n=1}^{N} w_n^* e^{j \frac{2\pi}{\lambda} (x_n \sin\theta \cos\phi + y_n \sin\theta \sin\phi + z_n \cos\theta)}.
    \label{eq:array_factor}
\end{align}
We note that (4) characterizes the radiation pattern of the array under the standard assumption of isotropic elements.

To simplify the analytical structure of \eqref{eq:array_factor} and facilitate the analysis of the beampattern, it is convenient to transform the angular coordinates $(\theta, \phi)$ into the spatial frequency domain (also referred to as direction cosines), defined as:
\begin{align}
u = \sin\theta \cos\phi, \;
v = \sin\theta \sin\phi.\label{eq:uv_definition}
\end{align}
By substituting the variables in \eqref{eq:uv_definition} into \eqref{eq:array_factor}, the steering vector and array factor can be reformulated as a function of $u$ and $v$:
\begin{align}
\text{AF}(u, v | \mathbf{w}, \mathbf{P}) = \sum_{n=1}^{N} w_n^* e^{j \frac{2\pi}{\lambda} (x_n u + y_n v + z_n \sqrt{1-u^2-v^2})}.
\end{align}
The resulting beampattern, denoted by $P(u, v | \mathbf{w},\mathbf{P})$, represents the power distribution over the spatial domain. 
It is given by the squared magnitude of the array factor:
\begin{align}
P(u, v | \mathbf{w}, \mathbf{P}) &= \left| \text{AF}(u, v | \mathbf{w}, \mathbf{P}) \right|^2 \nonumber \\
&= \left| \mathbf{w}^{\mathsf{H}}\mathbf{a}(u, v, \mathbf{P}) \right|^2.\label{eq:beampattern}
\end{align}

Now, suppose the array steers the beam towards a specific target direction located at the spatial frequency direction $(u_0, v_0)$. 
To maximize the array gain in the desired direction, we employ the normalized conjugate beamforming (i.e., matched filter) weight vector, defined as:
\begin{align}
\mathbf{w}_\mathrm{MF} = \frac{1}{\sqrt{N}} \mathbf{a}(u_0, v_0, \mathbf{P}).
\label{eq:matched_filter}
\end{align}
With the matched-filter weight vector in \eqref{eq:matched_filter}, the beampattern $P(u,v|\mathbf{w}_\mathrm{MF},\mathbf{P})$ represents the resulting spatial power distribution of the array. Ideally, the energy is concentrated at the target direction $(u_0, v_0)$ where the phase terms align coherently. 
However, the distribution of radiated power in directions other than the target (i.e., the sidelobe characteristics) is jointly determined by the beamforming weights and the geometric arrangement of the antenna elements.

\subsection{Performance Metrics}

To evaluate the effectiveness of the array geometry in suppressing unwanted interference, we focus on the radiation characteristics outside the main beam. First, we define the \textit{visible region} of the spatial frequencies, denoted by $\CMcal{R}$, which corresponds to the physical angular range of the hemisphere:
\begin{align}
\CMcal{R} = \{ (u, v) \in \mathbb{R}^2 \mid u^2 + v^2 \le 1 \}.
\end{align}
Within this visible region, the spatial domain is partitioned into the \textit{main-lobe region} $\Omega_{\text{ML}}$ and the \textit{sidelobe region} $\Omega_{\text{SL}}$. 
The main-lobe region is defined as a rectangular mask in the $u$-$v$ domain containing the target direction $(u_0, v_0)$, given by
\begin{equation}
\Omega_{\mathrm{ML}}
=
\left\{
(u,v)\in\CMcal{R} 
\ \middle|\
u_{\min}\le u\le u_{\max},\
v_{\min}\le v\le v_{\max}
\right\}. \nonumber
\end{equation}
The four boundaries $u_{\min}$, $u_{\max}$, $v_{\min}$, and $v_{\max}$ are obtained from the beampattern by identifying the first local minima surrounding the main beam.
Accordingly, the sidelobe region is defined as   $\Omega_{\text{SL}} = \CMcal{R} \setminus \Omega_{\text{ML}}$. 

The primary performance metric adopted in this work is the PSLL, which quantifies the maximum power in the sidelobe region and is formally defined as
\begin{align}
\text{PSLL}(\mathbf{w}, \mathbf{P}) = \max_{(u, v) \in \Omega_{\text{SL}}} P(u, v | \mathbf{w}, \mathbf{P}).\label{eq:psl_def}
\end{align}
The justification for employing the PSLL as the objective metric is that it directly bounds the worst-case interference leakage of the array.
Even if the total energy radiated outside the main beam is small, a single dominant sidelobe can concentrate that energy toward a specific direction, causing severe interference, signal degradation or facilitate eavesdropping.
Therefore, minimizing the PSLL is essential to strictly bound the maximum interference leakage in any spatial direction, thereby guaranteeing robust link performance.
Furthermore, PSLL serves as a standard benchmark in antenna array synthesis, allowing for a consistent evaluation of the proposed geometry against conventional designs.


\section{Sparse Array and Grating Lobe}

In this section, we explain the fundamental characteristics of sparse antenna arrays and the resulting interference phenomenon known as GLs. We assume that the array element locations ${\bf{p}}_n$ are fixed throughout this section. 
A sparse array is defined as an antenna configuration where the Euclidean distance between distinct elements, $\|\mathbf{p}_n - \mathbf{p}_m\|_2$, is larger than the standard half-wavelength limit (i.e., $\|\mathbf{p}_n - \mathbf{p}_m\|_2 > \lambda/2$ for $n \neq m$). 
The half-power beamwidth (HPBW) is approximately inversely proportional to the effective aperture:
\begin{align} \label{eq:hpbw}
\text{HPBW} \approx \frac{\lambda}{L_{\text{eff}}},
\end{align}
where $L_{\text{eff}}$ denotes the effective aperture dimension along the dimension of interest. 
For a half-wavelength-spaced UPA, increasing the aperture requires more antenna elements, which incurs prohibitive hardware cost. Sparse arrays resolve this tension by distributing a fixed number of elements over an expanded aperture with inter-element spacing exceeding $\lambda/2$, thereby decoupling spatial resolution from hardware complexity.

\begin{figure}[!t] 
\centering
  \subfigure[]{
    \includegraphics[width=0.9\columnwidth]{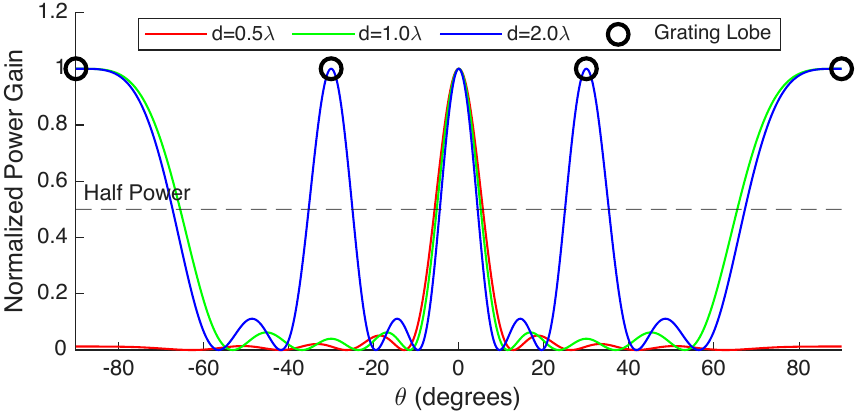}
    \label{fig:ULA_compare_d}
  }
  \vfill
  \subfigure[]{
    \includegraphics[width=0.9\columnwidth]{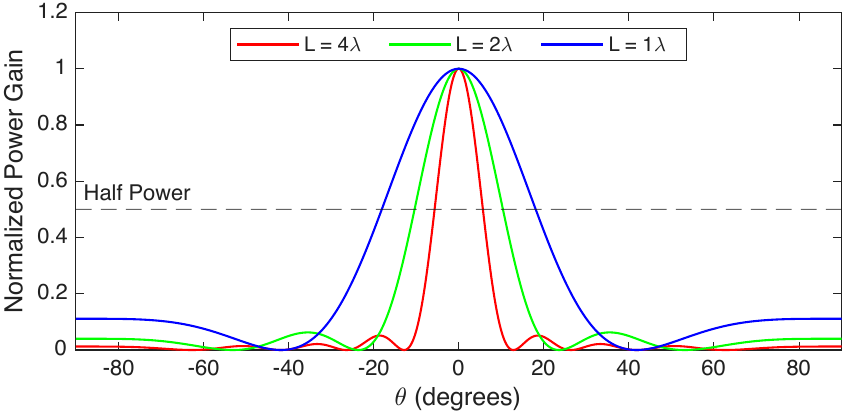}
    \label{fig:ULA_compare_L}
  }
  \caption{Normalized power gain of a UPA steered to broadside ($\theta_0 = 0^\circ$) with matched-filter weights. (a)~Fixed effective aperture $L_{\text{eff}} = 4\lambda$ with varying inter-element spacing $d$. For the larger spacings shown, GLs enter the visible region. (b)~Fixed inter-element spacing $d = 0.5\lambda$ with varying effective aperture $L_{\text{eff}}$. A larger aperture yields a narrower main beam without introducing grating lobes. }
  \label{fig:ula}
\end{figure}

Fixing $d = 0.5\lambda$ and increasing $L_{\text{eff}}$ narrows the main beam without artifacts (Fig.~\ref{fig:ULA_compare_L}), whereas enlarging the aperture by widening $d$ beyond $\lambda/2$ can introduce GLs that are indistinguishable in magnitude from the main beam (Fig.~\ref{fig:ULA_compare_d}).

\subsection{Spatial Aliasing and Grating Lobes}
\label{subsec:gl}

When the inter-element spacing exceeds $\lambda/2$ the array undersamples the field in space, analogous to sampling below the Nyquist rate, and the resulting spatial aliasing might produce GLs within the visible region.
To formalize this, consider a uniform linear array with inter-element spacing $d$. For a target direction $u_0$ (where $u = \sin\theta$), the relative phase shift between adjacent elements is
\begin{align}
\psi(u) = \frac{2\pi}{\lambda} d (u - u_0).
\end{align}
The array cannot distinguish $u_0$ from any direction $u$ whose phase shift differs by an integer multiple of $2\pi$, i.e.,
\begin{align}
\frac{2\pi}{\lambda} d (u - u_0) = 2\pi k, \quad k \in \mathbb{Z}.
\end{align}
Solving for $u$ yields the peak locations:
\begin{align}
u_k = u_0 + k \frac{\lambda}{d}. \label{eq:gl_condition}
\end{align}
The case $k=0$ corresponds to the main lobe, while any $k \neq 0$ with $u_k \in [-1,1]$ produces a GL. Two regimes follow:
\begin{itemize}
\item \textbf{Dense array ($d \le \lambda/2$):} The peak spacing satisfies $\lambda/d \ge 2$, which equals the full span of the visible region $[-1,1]$. Hence no $k \neq 0$ solution falls within the visible region.
\item \textbf{Sparse array ($d>\lambda/2$):} The peak spacing $\lambda/d < 2$ allows one or more aliased copies to enter the visible region, producing GLs with magnitude identical to the main beam.
\end{itemize}

\subsection{Difficulty in Grating Lobe Mitigation} \label{subsec:gl_difficulty}

Despite the severity of GLs, conventional spatial filtering techniques such as ZF and MVDR are ineffective against them. These methods rely on the linear independence of the steering vectors associated with the desired and interfering directions. However, in a uniform sparse array with $d > \lambda/2$, this condition is violated. Specifically, the $n$-th element of the steering vector at a GL direction $u_k = u_0 + k\lambda/d$ satisfies
\begin{align}
[\mathbf{a}(u_k)]_n 
&= e^{j \frac{2\pi}{\lambda} n d (u_k - u_0)} \cdot [\mathbf{a}(u_0)]_n 
= \underbrace{e^{j 2\pi n k}}_{=1} \cdot [\mathbf{a}(u_0)]_n,
\end{align}
since both $n$ and $k$ are integers. This yields $\mathbf{a}(u_k) \equiv \mathbf{a}(u_0)$, meaning the array physically cannot distinguish the main beam from its GLs. Consequently, any weight vector $\mathbf{w}$ satisfying the distortionless constraint $\mathbf{w}^{\mathsf{H}} \mathbf{a}(u_0) = 1$ necessarily produces
\begin{align}
|\mathbf{w}^{\mathsf{H}} \mathbf{a}(u_k)| = |\mathbf{w}^{\mathsf{H}} \mathbf{a}(u_0)| = 1,
\end{align}
and no linear spatial filter can suppress the GL without simultaneously nulling the desired signal. This impossibility motivates the need to break the spatial periodicity of the array geometry itself, which is the subject of the next section.

\section{Proposed Two-Stage Method}
In this section, we describe the proposed method to mitigate GLs. As established in the previous section, conventional digital beamforming is ineffective against the spatial ambiguities arising from periodic sparsity. 
To overcome this limitation, we leverage the MA architecture. 


Specifically, we propose a two-stage optimization framework. In the first stage, referred to as the ``array position design" stage, we optimize the antenna positions $\mathbf{P}$ to break the spatial periodicity and reduce the aggregate sidelobe power. In the second stage, which we refer to as the beamforming optimization stage, given the optimized geometry, we design the beamforming weights $\mathbf{w}$ to mitigate the peak sidelobe. This sequential approach effectively eliminates the structural cause of GLs while maintaining computational tractability.




\subsection{First Stage: Array Position Design} \label{subsec:first_stage}


The main goal of the array position design stage is to suitably determine the element locations $\{\mathbf{p}_n\}_{n=1}^N$, collected in $\mathbf{P}$.
Ideally, one may allow each antenna element to move independently within a continuous aperture $\Omega$ to fully exploit positional flexibility (i.e., $\mathbf{p}_n \in \Omega$ for all $n$). 
However, fully independent motion for all $N$ elements is typically impractical due to the prohibitive mechanical complexity, increased manufacturing cost, and stringent constraints on calibration and control overhead \cite{Zhu2024_MA_Architectures}.  


Motivated by the practical constraints, we consider three structured subarray architectures. 
For instance, consider a $4\times 4$ UPA partitioned into four $2\times 2$ subarrays, as illustrated in Fig.~\ref{fig:Geom_Example_UPA}. By operating at the subarray level, each architecture requires only a small number of control parameters per tile, significantly reducing the mechanical and calibration overhead compared to per-element actuation. We consider three such structures:

\begin{figure*}[t]
  \centering
  \subfigure[Initial State (UPA)]{\label{fig:Geom_Example_UPA}\includegraphics[width=0.24\textwidth]{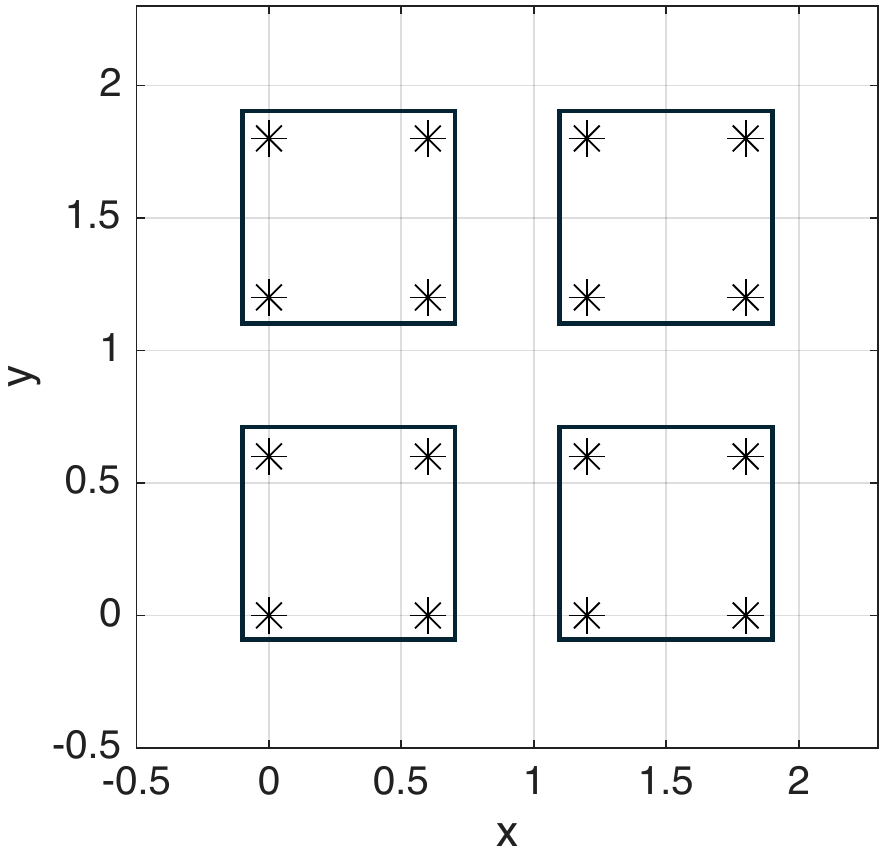}}
  \hfill
  \subfigure[Rotating Subarrays]{\label{fig:Geom_Example_Rotating}\includegraphics[width=0.24\textwidth]{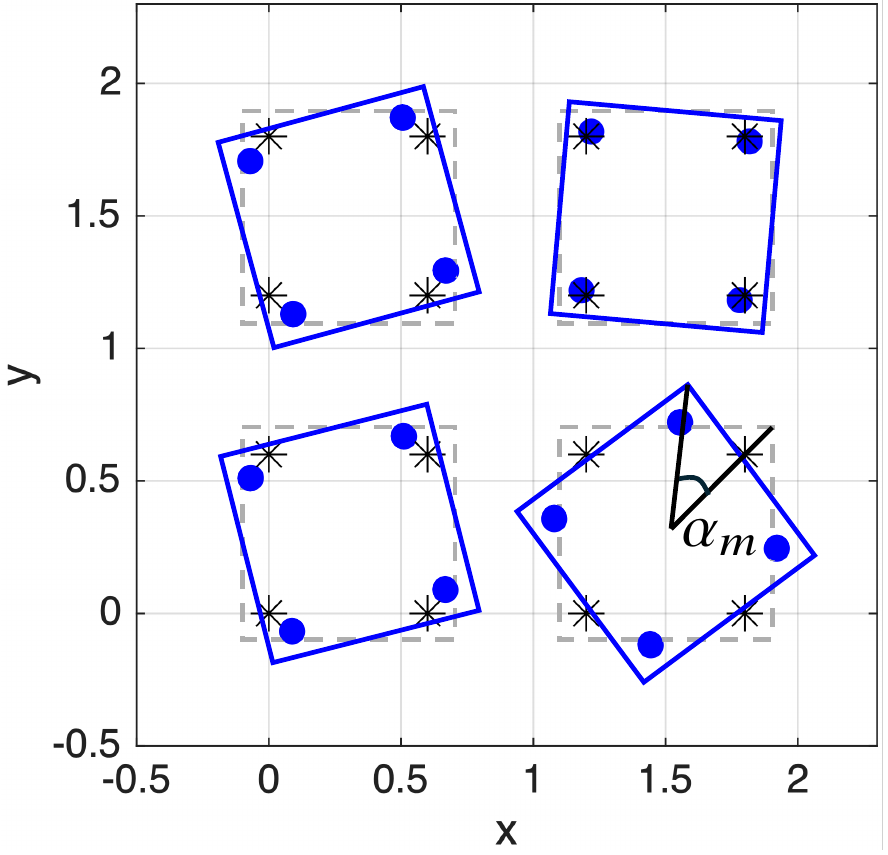}}
  \hfill
  \subfigure[Sliding Subarrays]{\label{fig:Geom_Example_Sliding}\includegraphics[width=0.24\textwidth]{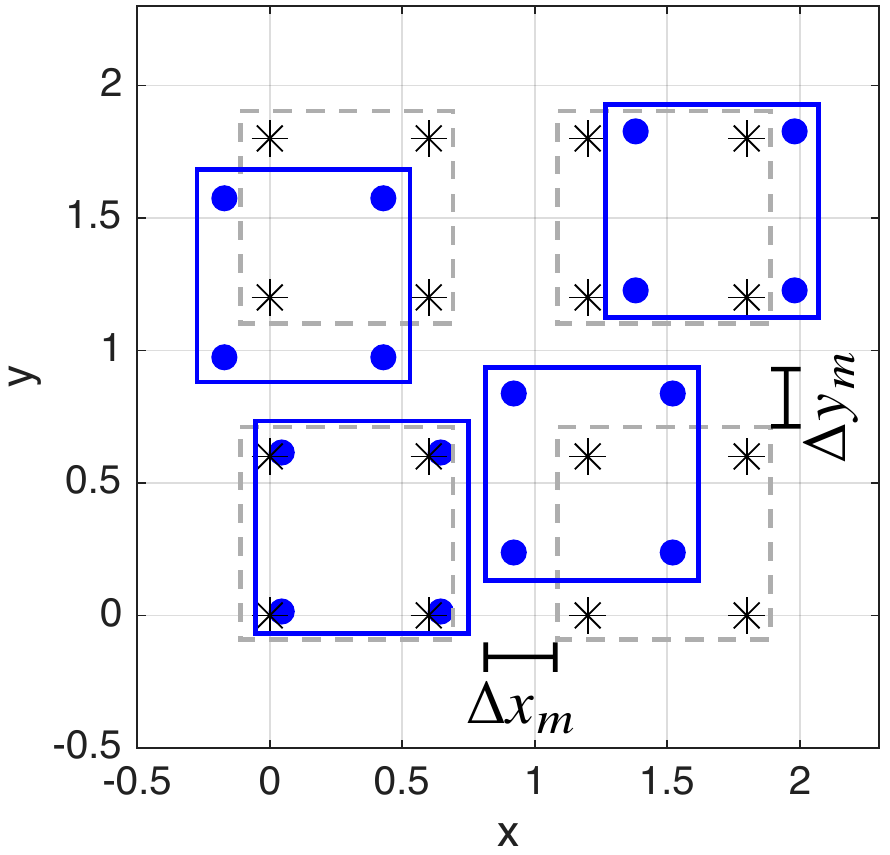}}
  \hfill
  \subfigure[Elevating Subarrays]{\label{fig:Geom_Example_Elevating}\includegraphics[width=0.24\textwidth]{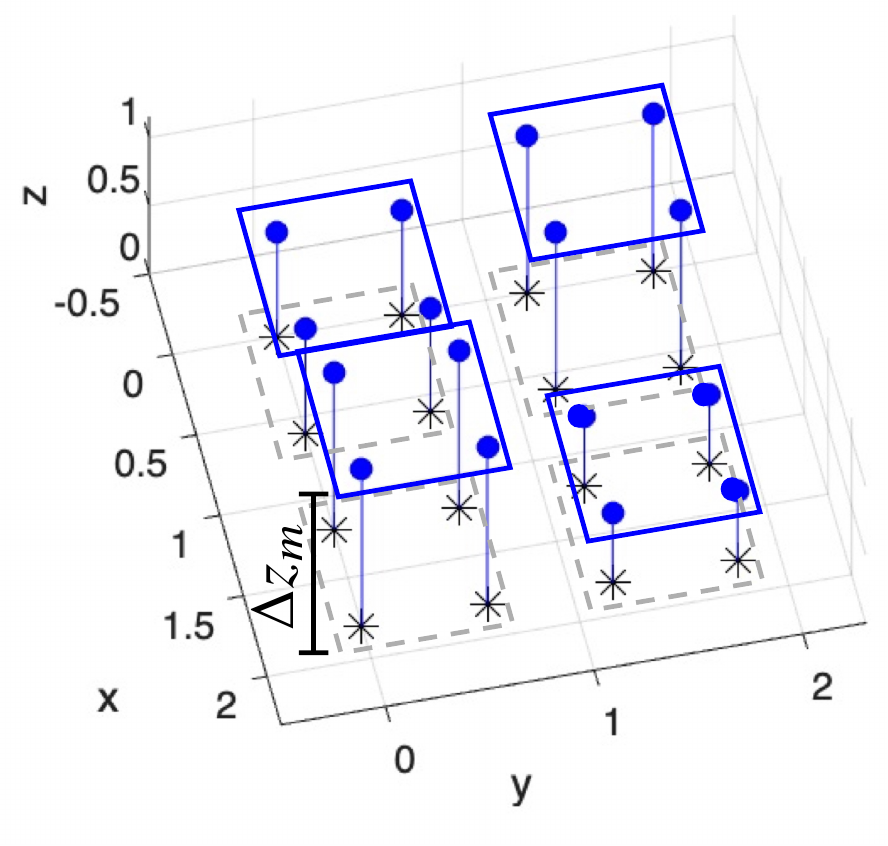}}
  
  \caption{Illustration of subarray architectures for a $4\times 4$ UPA partitioned into four $2\times 2$ subarrays. (a)~Initial UPA geometry. (b)~Rotating subarrays: each tile rotates in-plane by angle $\alpha_m$ about its center. (c)~Sliding subarrays: each tile translates within the aperture plane by $[\Delta x_m, \Delta y_m]^{\sf T}$. (d)~Elevating subarrays: each tile moves along the $z$-axis by $\Delta z_m$.}
  \label{fig:Geom_Example}
\end{figure*}

\begin{enumerate}
    \item \textbf{Rotating subarray:} 
    The $m$-th subarray is allowed to rotate in-plane about a prescribed pivot point $\mathbf{p}_{m,c}$ (e.g., its geometric center) with angle $\alpha_m$.
    An example of this method is shown in Fig.~\ref{fig:Geom_Example_Rotating}.
    This architecture preserves all intra-subarray element spacings while changing the global element coordinates and the relative spatial relationships among different subarrays, enabling beampattern shaping with a low-dimensional set of rotation parameters.

    \item \textbf{Sliding subarray:}
    Each subarray is allowed to translate slightly within the $x-y$ plane, i.e., along the horizontal and vertical directions.
    The translation of the $m$-th subarray can be modeled by a 2-D displacement vector $\Delta\mathbf{t}_m=[\Delta x_m,\Delta y_m,0]^{\mathsf{T}}$ constrained to a small feasible region (e.g., a box or disk), capturing practical limits such as mounting rails and collision avoidance.
    An example of this method is shown in Fig.~\ref{fig:Geom_Example_Sliding}.
    This architecture perturbs the subarray-to-subarray spacing and alignment, providing additional degrees of freedom to control the spatial spectrum while maintaining a simple mechanical implementation. For simplicity, we use a box feasible region, constraining the norm of $\Delta x_m$ and $\Delta y_m$ respectively for all $m$.

    \item \textbf{Elevating subarray:}
    Each subarray is allowed to move along the out-of-plane (normal) direction, i.e., the $z$-axis.
    The displacement of the $m$-th subarray is represented by a scalar offset $\Delta z_m$ within a prescribed range.
    The example of this method is shown in Fig.~\ref{fig:Geom_Example_Elevating}.
    This architecture introduces controlled nonplanarity, which effectively provides extra phase diversity across the aperture and can be exploited for further beampattern shaping, while retaining a structured and mechanically feasible motion model.
\end{enumerate}

Based on these subarray structures, we formulate the optimization problem for the array position design stage. The core objective is
common across all three architectures: minimizing a sampled aggregate sidelobe metric over the sidelobe region $\Omega_{\text{SL}}$, while
keeping the beamforming weights fixed to the matched-filter solution in \eqref{eq:matched_filter}. 
Our choice to adopt the aggregate sidelobe power as the objective is motivated by two considerations. First, unlike the peak sidelobe level (PSLL), which depends solely on the largest sidelobe, the aggregate sidelobe power accounts for variations across the entire sidelobe region. This allows the GA to distinguish between candidate geometries even when their peak sidelobe levels remain similar, providing more informative fitness evaluations during the search. Second, minimizing the aggregate sidelobe power encourages an overall reduction in sidelobe energy, providing a useful initial geometry for the subsequent weight optimization stage, where the PSLL is directly minimized.

Since each subarray architecture possesses a distinct set of configurable degrees of freedom, i.e., rotation angles for the rotating architecture, translational displacements for the sliding architecture, and out-of-plane offsets for the elevating architecture, the geometric parameterization and the associated feasibility
constraints must be tailored to the considered subarray structure. 
We present the optimization problem for each architecture below.

{\textbf{Rotating subarray}}: Since the rotating architecture permits only in-plane rotation of each subarray around its geometric center, the array position design problem is formulated by incorporating the rotation angles $\boldsymbol{\alpha} = [\alpha_1, \ldots, \alpha_M]^{\mathsf{T}}$ as the sole control parameters:
\begin{subequations}
        \begin{align}
            \label{eq:rotating_optimization_1}
            \min_{\boldsymbol{\alpha}}\quad &\sum_{(u,v)\in\Omega_{\text{SL}}}P(u,v|\mathbf{w}', \mathbf{P}(\boldsymbol{\alpha}))\\
            \label{eq:rotating_optimization_2}
            \text{s.t}\quad &\mathbf{w}' = \frac{1}{\sqrt{N}} \mathbf{a}(u_0, v_0, \mathbf{P}(\boldsymbol{\alpha}))\\
            \label{eq:rotating_optimization_3}
            &\mathbf{p}_n(\alpha_m) = \mathbf{R}_z(\alpha_m)(\mathbf{p}_n^0 - \mathbf{p}_{m,c}) + \mathbf{p}_{m,c}, \nonumber \\
            & \forall n\in\{m\text{-th subarray}\}\\
            \label{eq:rotating_optimization_4}
            &0\le\alpha_m\le \alpha_{\text{max}}, \; 1\le m\le M  
        \end{align}
        \label{eq:rotating_optimization}
    \end{subequations}
Constraint \eqref{eq:rotating_optimization_3} specifies the geometric mapping from the rotation angles to the element positions,
where $\mathbf{R}_z(\alpha_m)$ is the $3\times 3$ rotation matrix
\begin{align}
    \mathbf{R}_z(\alpha_m) = 
    \begin{bmatrix} 
        \cos\alpha_m & -\sin\alpha_m & 0\\ 
        \sin\alpha_m & \cos\alpha_m  & 0 \\
        0 & 0 & 1
    \end{bmatrix},
\end{align}
and $\mathbf{p}_{m,c}$ denotes the pivot point
of the $m$-th subarray. 
Once the optimal rotation angles $\boldsymbol{\alpha}_{\text{opt}}$ are obtained, the optimized
positions $\mathbf{P}_{\text{opt}}$ are recovered via \eqref{eq:rotating_optimization_3}.
Constraint \eqref{eq:rotating_optimization_4} restricts the rotation range to
avoid overlapping configurations due to the rotational symmetry of
the subarray; for instance, $\alpha_{\max} = 90^\circ$ for a square
subarray. 

{\textbf{Sliding subarray}}: In this architecture, each subarray is allowed to translate within the $x-y$ plane, with the displacement of the $m$-th subarray parameterized by $\Delta\mathbf{t}_m = [\Delta x_m, \Delta y_m, 0]^{\sf T}$.
Accordingly, the position of each element belonging to the $m$-th subarray is mapped as
$\mathbf{p}_n(\Delta\mathbf{t}_m) = \mathbf{p}_n^0+\Delta\mathbf{t}_m,$
and the resulting array geometry is denoted by $\mathbf{P}(\Delta\mathbf{t})=[\mathbf{p}_1,...\mathbf{p}_N].$
The corresponding
optimization problem is given by:
\begin{subequations}
        \begin{align}
            \label{eq:sliding_optimization_1}
            \min_{\Delta\mathbf{t}}\quad &\sum_{(u,v)\in\Omega_{\mathrm{SL}}}P(u,v|\mathbf{w}', \mathbf{P}(\Delta\mathbf{t}))\\
            \label{eq:sliding_optimization_2}
            \mathrm{s.t}\quad &\mathbf{w}' = \frac{1}{\sqrt{N}} \mathbf{a}(u_0, v_0, \mathbf{P}(\Delta\mathbf{t}))\\
            \label{eq:sliding_optimization_3}
            &| \Delta x_m | \le \Delta_{\mathrm{max},x}, | \Delta y_m | \le \Delta_{\mathrm{max},y}, 1\le m\le M
        \end{align}
        \label{eq:sliding_optimization}
    \end{subequations}
Here, the positions are directly expressed as an additive perturbation
to the initial UPA layout $\mathbf{P}^0$. Constraint
\eqref{eq:sliding_optimization_3} confines each subarray
displacement to a box-shaped feasible region to prevent inter-subarray
collisions. The optimized positions are obtained as
$\mathbf{P}_{\mathrm{opt}} = \mathbf{P}(\Delta\mathbf{t}_\mathrm{opt})$.

\textbf{Elevating subarray:} In this architecture, each subarray is allowed to move along the out-of-plane ($z$-axis) direction, with the displacement of the $m$-th subarray parameterized by a scalar offset $\Delta z_m$.
Accordingly, the position of each element belonging to the $m$-th subarray is mapped as
$\mathbf{p}_n(\Delta z_m) = \mathbf{p}_n^0+[0,0,\Delta z_m]^{\sf T}.$
The resulting array geometry is denoted by
$\mathbf{P}(\Delta\mathbf{z})=[\mathbf p_1,\ldots,\mathbf p_N],$
where $\Delta\mathbf{z}=[\Delta z_1,...,\Delta z_M]^{\sf T}.$
This introduces controlled nonplanarity across the aperture, providing additional phase diversity for beampattern shaping.
The corresponding optimization problem is given by:
\begin{subequations}
    \begin{align}
        \label{eq:elevating_optimization_1}
        \min_{\Delta\mathbf{z}}\quad 
        &\sum_{(u,v)\in\Omega_{\mathrm{SL}}}
        P(u,v|\mathbf{w}', \mathbf{P}(\Delta\mathbf{z}))\\
        \label{eq:elevating_optimization_2}
        \mathrm{s.t}\quad 
        &\mathbf{w}' = \frac{1}{\sqrt{N}} 
        \mathbf{a}(u_0, v_0, \mathbf{P}(\Delta\mathbf{z}))\\
        \label{eq:elevating_optimization_3}
        &0 \le \Delta z_m \le \Delta_{\mathrm{max},z},\;
        1\le m\le M
    \end{align}
    \label{eq:elevating_optimization}
\end{subequations}
Here, the positions are obtained by appending a $z$-axis offset to
the initial planar geometry $\mathbf{P}^0$. Constraint
\eqref{eq:elevating_optimization_3} bounds the elevation range to reflect practical height limitations. 
The optimized positions are obtained as $\mathbf{P}_{\mathrm{opt}} = \mathbf{P}(\Delta\mathbf{z}_\mathrm{opt})$.

\subsection{Genetic Algorithm}
The optimization problems formulated in \eqref{eq:rotating_optimization}, \eqref{eq:sliding_optimization},
and \eqref{eq:elevating_optimization} are challenging to solve because the objective function is highly non-convex with respect to the geometric control parameters, exhibiting numerous local minima across the feasible space. To address this, we employ a GA, a class of metaheuristic approaches that has been
actively adopted for non-convex antenna position optimization in movable array systems \cite{nianzu:arxiv:25, le:twc:24}. 


\textbf{Population Initialization:}
The GA begins by generating a random initial population of
$N_{\text{pop}}$ individuals, where each individual encodes a
candidate set of geometric control parameters (i.e., rotation angles
$\boldsymbol{\alpha}$, translational displacements $\Delta\mathbf{t}$,
or elevation offsets $\Delta\mathbf{z}$, depending on the chosen
architecture). Since the feasibility constraints
\eqref{eq:rotating_optimization_4},
\eqref{eq:sliding_optimization_3}, and
\eqref{eq:elevating_optimization_3} are all box constraints, they are
naturally enforced by restricting the search domain of each variable
to its prescribed lower and upper bounds throughout the initialization,
crossover, and mutation operations.

\textbf{Fitness Evaluation:} For each individual, the 3D array factor is computed via
\eqref{eq:array_factor} with the beamforming weights fixed to the
matched-filter solution in \eqref{eq:matched_filter}. The fitness
value is then evaluated as the sampled aggregate sidelobe metric, defined as
\begin{align}
    f(\boldsymbol{\xi}) = \sum_{(u,v)\in\Omega_{\text{SL}}}
    P(u,v|\mathbf{w}',\mathbf{P}(\boldsymbol{\xi})),
    \label{eq:fitness}
\end{align}
where $\boldsymbol{\xi}$ denotes the control parameter vector of the individual. We adopt the sampled aggregate sidelobe metric rather than the PSLL as the GA fitness function because it accounts for the sidelobe behavior over the entire sampled region rather than being determined solely by a single peak sample. This provides a broader measure of the sidelobe distribution during geometry optimization, whereas the PSLL is directly minimized in the subsequent weight-optimization stage.

\textbf{Selection and Reproduction:} Based on the fitness scores, the algorithm selects parent individuals
to produce the next generation. A set of elite individuals with the
lowest fitness values is directly carried over to preserve
high-quality solutions. The remaining offspring are generated through
crossover, which combines the parameter vectors of two parents, and
mutation, which introduces random perturbations to a single parent.
Mutation serves as a stochastic exploration mechanism that prevents
premature convergence to local optima.

\textbf{Termination:} The fitness evaluation and reproduction steps are repeated over
successive generations until a stopping criterion is met. The
algorithm terminates when a maximum number of generations
$G_{\max}$ is reached.

The overall procedure is summarized in Algorithm~\ref{alg:ga}.

\begin{algorithm}[t]
\caption{GA-Based Array Position Optimization (First Stage)}
\label{alg:ga}
\SetKwInOut{Input}{Input}
\SetKwInOut{Output}{Output}
\Input{Array parameters $(N, d, \lambda)$, target direction
$(\theta_0, \phi_0)$, initial positions $\mathbf{P}^0$, population
size $N_{\text{pop}}$, max generations $G_{\max}$}
\Output{Optimized positions $\mathbf{P}_{\text{opt}}$}
Randomly initialize population
$\{\boldsymbol{\xi}^{(i)}\}_{i=1}^{N_{\text{pop}}}$ within the
feasible set\;
\For{$g = 1, 2, \ldots, G_{\max}$}{
    \For{$i = 1, 2, \ldots, N_{\text{pop}}$}{
        Compute $\mathbf{P}(\boldsymbol{\xi}^{(i)})$ via the
        geometric mapping\;
        Set $\mathbf{w}' = \frac{1}{\sqrt{N}}
        \mathbf{a}(u_0, v_0,
        \mathbf{P}(\boldsymbol{\xi}^{(i)}))$\;
        Evaluate fitness $f(\boldsymbol{\xi}^{(i)})$ via
        \eqref{eq:fitness}\;
    }
    Record $\boldsymbol{\xi}^{\star}_g = \arg\min_i
    f(\boldsymbol{\xi}^{(i)})$\;
    
    Select elite individuals and carry over to next generation\;
    Generate offspring via crossover and mutation\;
    Update population\;
}
Recover $\mathbf{P}_{\text{opt}}$ from
$\boldsymbol{\xi}^{\star}$ via the geometric mapping\;
\Return{$\mathbf{P}_{\text{opt}}$}\;
\end{algorithm}

\subsection{Second Stage: Beamforming Optimization}
With the optimized array geometry $\mathbf{P}_{\text{opt}}$ obtained from the first stage, we now turn to the design of the beamforming weights $\mathbf{w}$. Since the position optimization alters the array geometry and consequently reshapes the main beam, the main-lobe region $\Omega_{\text{ML}}$ is recomputed based on the updated beam
pattern before proceeding. The second-stage problem is then
formulated as follows:
\begin{subequations}
    \label{eq:weight_optimization}
    \begin{align}
        \label{eq:weight_optimization_1}
        \min_{\mathbf{w}}\quad
        &\text{PSLL}(\mathbf{w},\mathbf{P}_{\text{opt}})\\
        \label{eq:weight_optimization_2}
        \text{s.t}\quad
        &\text{AF}(u_0,v_0|\mathbf{w},
        \mathbf{P}_{\text{opt}}) = \sqrt{N}
    \end{align}
\end{subequations}
The objective \eqref{eq:weight_optimization_1} directly minimizes the PSLL over the sidelobe region.
Constraint \eqref{eq:weight_optimization_2} fixes the phase of the array factor at the target direction to be real and nonnegative, thereby eliminating the rotational ambiguity in the weight vector that would otherwise make the solution nonunique.

We now show that problem~\eqref{eq:weight_optimization} is convex. We begin by establishing the convexity of the
objective function. For any fixed direction $(\theta,\phi)$ and fixed
positions $\mathbf{P}_{\text{opt}}$, the array factor can be written as
\begin{align}
    \text{AF}(u,v\,|\,\mathbf{w},\mathbf{P}_{\text{opt}})
    = \mathbf{w}^{\sf H}\mathbf{a}(u,v,\mathbf{P}_{\text{opt}}),
\end{align}
which is affine in $\mathbf{w}$ since
$\mathbf{a}(u,v,\mathbf{P}_{\text{opt}})$ is a constant vector
determined solely by the geometry. The beampattern is given by
\begin{align}
    & P(u,v\,|\,\mathbf{w},\mathbf{P}_{\text{opt}})
    = \bigl|\mathbf{w}^{\sf H}
      \mathbf{a}(u,v,\mathbf{P}_{\text{opt}})\bigr|^2 \nonumber \\
    & = \mathbf{w}^{\sf H}
      \mathbf{a}(u,v,\mathbf{P}_{\text{opt}})
      \mathbf{a}^{\sf H}(u,v,\mathbf{P}_{\text{opt}})
      \mathbf{w}
    = \mathbf{w}^{\sf H}\mathbf{A}(u,v)\,\mathbf{w},
\end{align}
where $\mathbf{A}(u,v) \triangleq
\mathbf{a}(u,v,\mathbf{P}_{\text{opt}})
\mathbf{a}^{\sf H}(u,v,\mathbf{P}_{\text{opt}})$ is a rank-one positive semidefinite matrix, i.e.,
$\mathbf{A}(u,v) \succeq \mathbf{0}$. Since a quadratic form $\mathbf{w}^{\sf H}\mathbf{A}\,\mathbf{w}$ is convex in $\mathbf{w}$ whenever $\mathbf{A} \succeq \mathbf{0}$~\cite{boyd2004convex}, the beam
pattern $P(u,v\,|\,\mathbf{w},\mathbf{P}_{\text{opt}})$ is convex
in $\mathbf{w}$ for every $(u,v)$. Then, the PSLL is expressed as 
\begin{equation}
    \text{PSLL}(\mathbf{w},\mathbf{P}_{\text{opt}})
    = \max_{(u,v)\,\in\,\Omega_{\text{SL}}}\;
      \mathbf{w}^{\sf H}\mathbf{A}(u,v)\,\mathbf{w},
\end{equation}
which is the pointwise maximum of a family of convex functions indexed
by $(u,v)$. Since the pointwise maximum preserves
convexity~\cite{boyd2004convex}, the objective is convex in $\mathbf{w}$.

Now we verify that the constraint set is also convex.
Constraint \eqref{eq:weight_optimization_2} is affine in $\mathbf{w}$.
Therefore, problem~\eqref{eq:weight_optimization} is convex, and its global optimum $\mathbf{w}_{\text{opt}}$ can be efficiently obtained via standard convex solvers.

In practice, the problem can be reformulated as a
second-order cone program (SOCP) by introducing an auxiliary variable
$t$ to represent the epigraph of the PSLL:
\begin{subequations}
    \label{eq:socp}
    \begin{align}
        \min_{\mathbf{w},\, t}\quad & t \\
        \text{s.t.}\quad
        & \bigl|\mathbf{a}^{\sf H}(u,v,\mathbf{P}_{\text{opt}})
          \mathbf{w}\bigr|^2 \le t,\quad
          \forall (u,v) \in \Omega_{\text{SL}} \\
        & \mathbf{a}^{\sf H}(u_0,v_0,
          \mathbf{P}_{\text{opt}})\mathbf{w} = \sqrt{N}
    \end{align}
\end{subequations}
This SOCP formulation can be efficiently solved using off-the-shelf
convex optimization solvers such as CVX~\cite{cvx} with guaranteed
global optimality.

\begin{algorithm}[t]
\caption{Two-stage algorithm}
\SetKwInOut{Input}{Input}
\SetKwInOut{Output}{Output}
\Input{Array parameters $(N, d, \lambda)$, target direction
$(\theta_0, \phi_0)$}
\Output{Optimized positions $\mathbf{P}_\mathrm{opt}$, optimized weights $\mathbf{w}_\mathrm{opt}$}
Initialize $\mathbf{P}^0$\;
Calculate $\mathbf{w}_{\mathbf{P}^0}$ according to \eqref{eq:matched_filter}\;
Calculate beampattern with $\mathbf{P}^0$ and $\mathbf{w}_{\mathbf{P}^0}$, then set initial main-lobe region $\Omega_{\mathrm{ML}}^0$\;
Update $\mathbf{P}_\mathrm{opt}$ by solving problem \eqref{eq:rotating_optimization}, \eqref{eq:sliding_optimization}, or \eqref{eq:elevating_optimization}, depending on the selected architecture\;
Calculate $\mathbf{w}_{\mathbf{P}_\mathrm{opt}}$ according to \eqref{eq:matched_filter}\;
Calculate beampattern with $\mathbf{P}_\mathrm{opt}$ and $\mathbf{w}_{\mathbf{P}_\mathrm{opt}}$, then update main-lobe region\;
Update $\mathbf{w}_\mathrm{opt}$ by solving problem \eqref{eq:socp}\;
\Return{$\mathbf{P}_{\mathrm{opt}}, \mathbf{w}_{\mathrm{opt}}$}\;
\end{algorithm}


\begin{remark}[Computational complexity] \normalfont
Since the sidelobe region $\Omega_{\text{SL}}$ is a continuous domain, we discretize it into $L$ angular sample points $\{(u_\ell, v_\ell)\}_{\ell=1}^{L}$ for practical computation.
Each sample point introduces one second-order cone constraint in~\eqref{eq:socp}, so the total number of constraints grows linearly with $L$. With $N+1$ optimization variables and $L+2$ constraints, the per-iteration cost of an interior-point solver is $\mathcal{O}(N^2 L)$, and convergence is achieved within $\mathcal{O}(\sqrt{L})$ iterations~\cite{boyd2004convex}. 
\end{remark}

\section{Numerical Results}

\begin{figure}[!t]
  \centering
  \subfigure[]{\label{fig:Result_UPA_Geom}\includegraphics[width=0.42\linewidth]{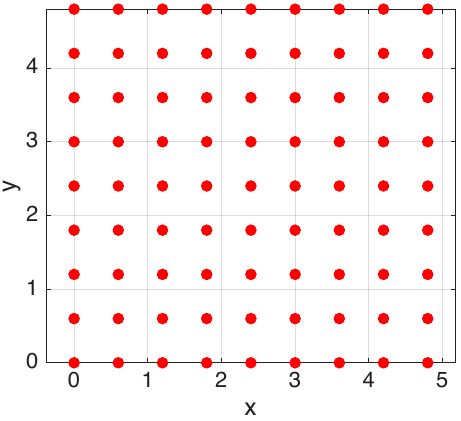}}
  \hfill
  \subfigure[]{\label{fig:Result_UPA_Plot}\includegraphics[width=0.56\linewidth]{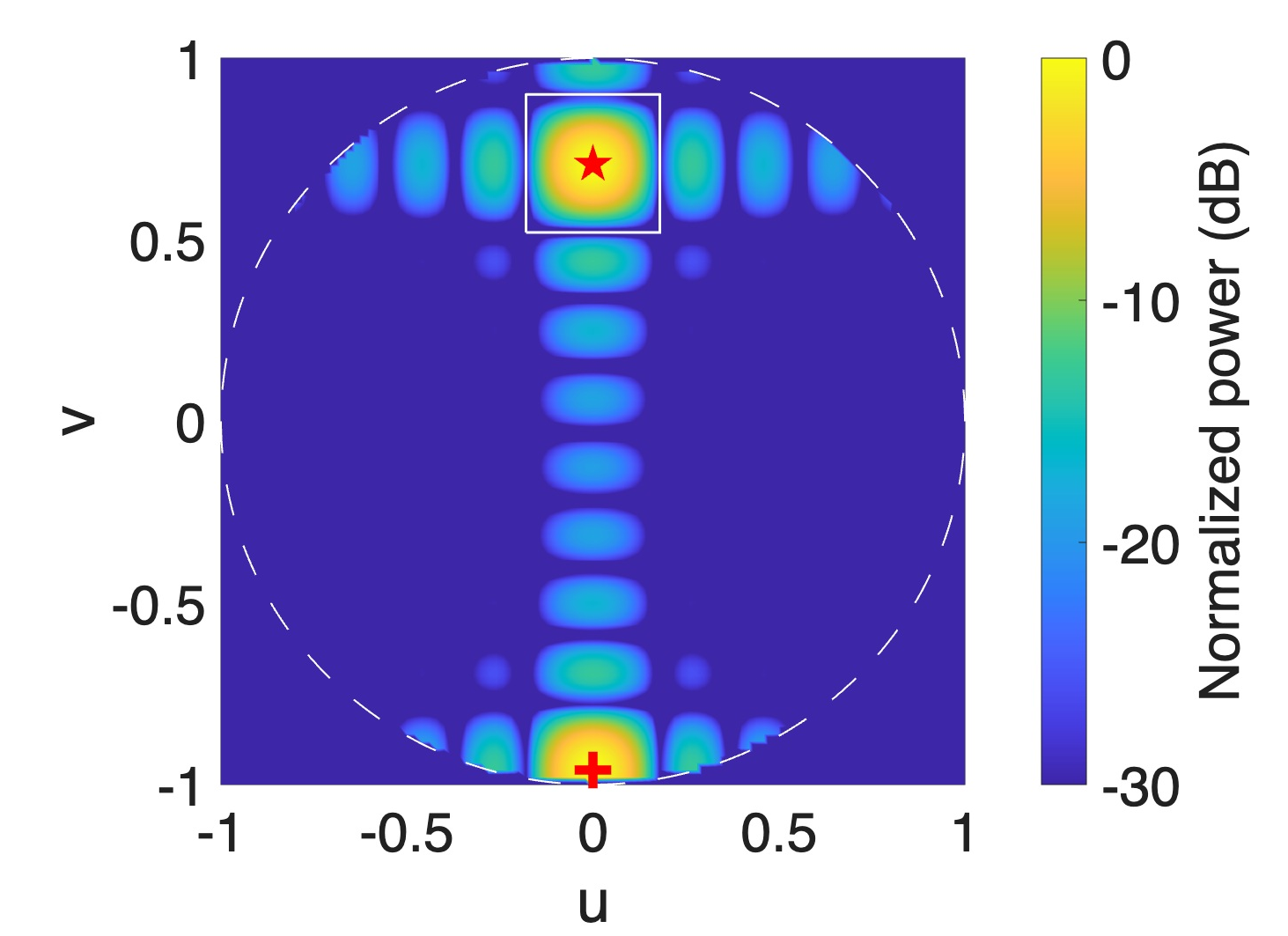}}

  \caption{Initial state (a) Array geometry (b) Beampattern on the $u$-$v$ plane with the MF weights in \eqref{eq:matched_filter}, in dB relative to the MF target-direction gain. The red star marks the target direction, the red cross the peak sidelobe (here, the GL), and the white rectangle the main-lobe region $\Omega_{\text{ML}}$.}
  \label{fig:Result_UPA}
\end{figure}

We consider a $9 \times 9$ UPA with $N = 81$ elements and inter-element spacing $d = 0.6\lambda$, which exceeds the Nyquist limit and induces GLs within the visible region, as an initial state of the antenna array.
The initial UPA lies on the $x$-$y$ plane, i.e., $z=0$ for all $n$.
The wavelength is normalized to $\lambda = 1$. The array is partitioned into $M = 9$ square subarrays of size $3 \times 3$.
The geometry of antenna array at initial state is depicted in Fig.~\ref{fig:Result_UPA_Geom}.
The target direction is set to $(\theta_0, \phi_0) = (45^\circ, 90^\circ)$, which is $(u_0,v_0)=(0,{\sqrt 2 \over2})$ in $u$-$v$ domain. The visible $u$-$v$ region is discretized using a uniform grid with spacings $\Delta u=\Delta v=0.02$, and only samples satisfying $u^2+v^2\le1$ are retained.
This grid is used for the two-dimensional beampattern evaluation; the HPBW is separately evaluated from interpolated angular cuts as described below.
For performance evaluation, the resulting beampattern power is normalized by the corresponding total transmit power, $\|\mathbf{w}\|^2_2$. The normalized gains are expressed in dB relative to the matched-filter target-direction gain under the same transmit-power budget.

Fig.~\ref{fig:Result_UPA_Plot} shows the array factor of the original UPA using the matched-filter weight in \eqref{eq:matched_filter}.
As shown in Fig.~\ref{fig:Result_UPA_Plot}, a peak with the same power as the main lobe is observed at $(u,v)=(0,-0.96)$.
This means that the GL is generated in the initial array configuration.
As explained in Section~\ref{subsec:gl_difficulty}, the steering vectors at the GL and target directions are identical in a uniform sparse array, so beamforming weight optimization on the initial UPA cannot attenuate the GL without attenuating the main lobe by the same amount. 

\subsection{Position Optimization}


Following our proposed two-stage algorithm, the first stage optimizes the subarray positions with the weights fixed to the matched-filter solution in \eqref{eq:matched_filter}. The objective is the aggregate sidelobe power in \eqref{eq:fitness}, which is evaluated over $\Omega_{\text{SL}} = \CMcal{R} \setminus \Omega_{\text{ML}}$.
The main-lobe region $\Omega_{\text{ML}}$ in the first stage is defined as the rectangular region bounded by the first minima flanking the target direction in each cut.
The main-lobe-region box is shown in Fig.~\ref{fig:Result_UPA_Plot} as a white rectangle.

The control parameters for each subarray architecture are set as follows: $\alpha_{\max} = 90^\circ$ for rotation (exploiting the square symmetry, with pivot at each tile's geometric center), $\Delta_{\max,x} = \Delta_{\max,y} = 0.5d$ for sliding (to prevent inter-subarray collisions), and $\Delta_{\max,z} = 2d$ for elevation (so that the maximum displacement is comparable to the sliding case in $\ell_1$ distance).

\begin{figure}
    \centering
    \includegraphics[width=0.9\linewidth]{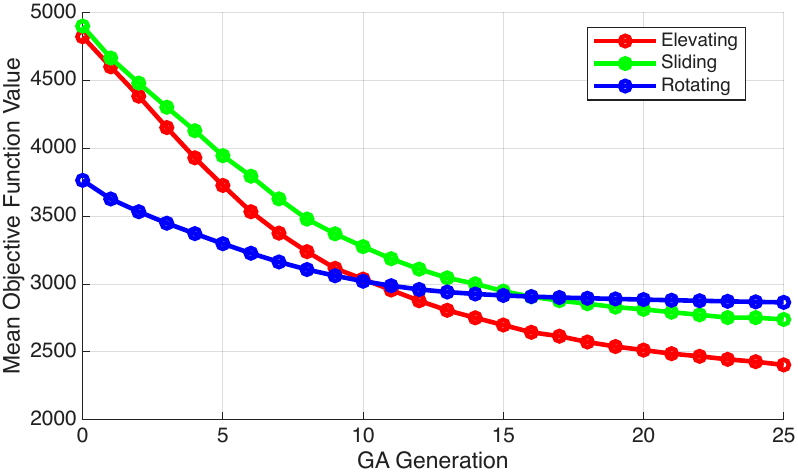}
    \caption{Population-mean of the objective function value $f(\boldsymbol{\xi})$ at each GA generation.}
    \label{fig:GA_Convergence}
\end{figure}

The GA is configured with a population size of $N_{\text{pop}}=20$ and a maximum of $G_{\max}=10$ generations, which serves as the sole stopping criterion. The generation limit is selected to balance computational complexity and sidelobe suppression performance. As observed in Fig.~\ref{fig:GA_Convergence}, the objective function decreases substantially within the first 10 generations, although further improvements are possible with additional generations.

\begin{figure*}[t]
  \centering
  \subfigure[Rotating subarray architecture]{\label{fig:Result_Rotation_PosOpt_Plot}\includegraphics[width=0.325\textwidth]{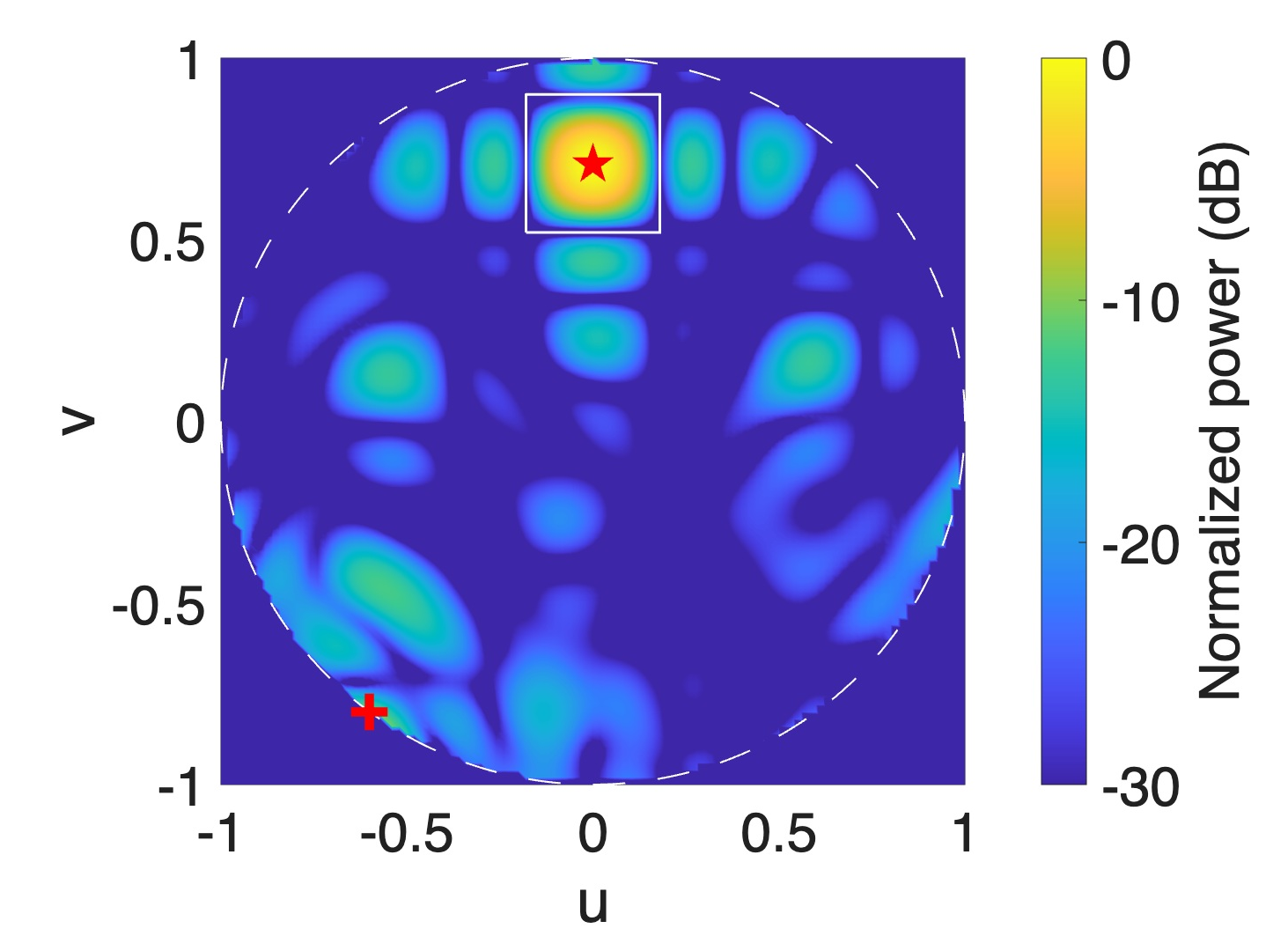}}
  \hfill
  \subfigure[Sliding subarray architecture]{\label{fig:Result_Slidng_PosOpt_Plot}\includegraphics[width=0.325\textwidth]{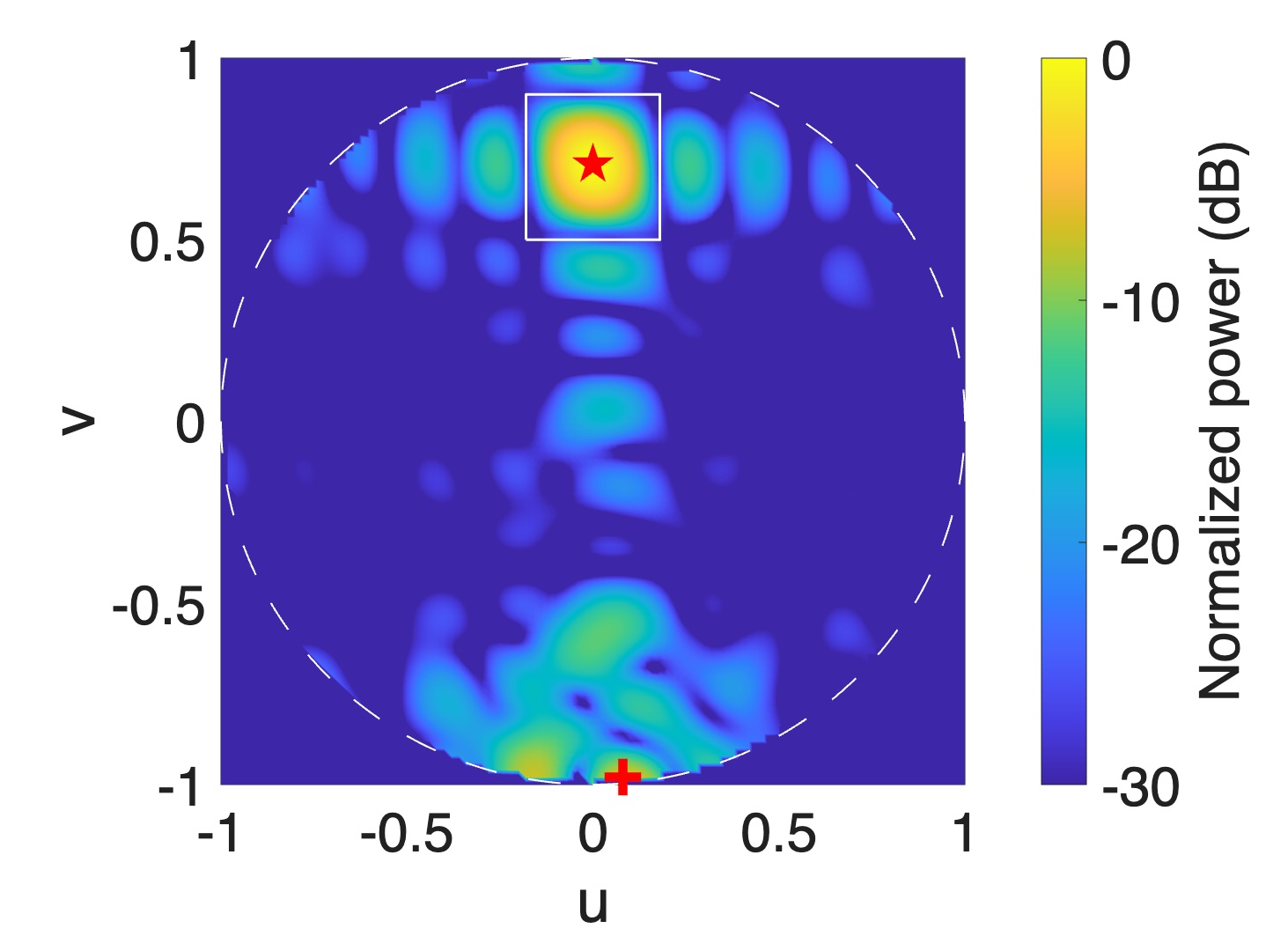}}
  \hfill
  \subfigure[Elevating subarray architecture]{\label{fig:Result_Elevation_PosOpt_Plot}\includegraphics[width=0.325\textwidth]{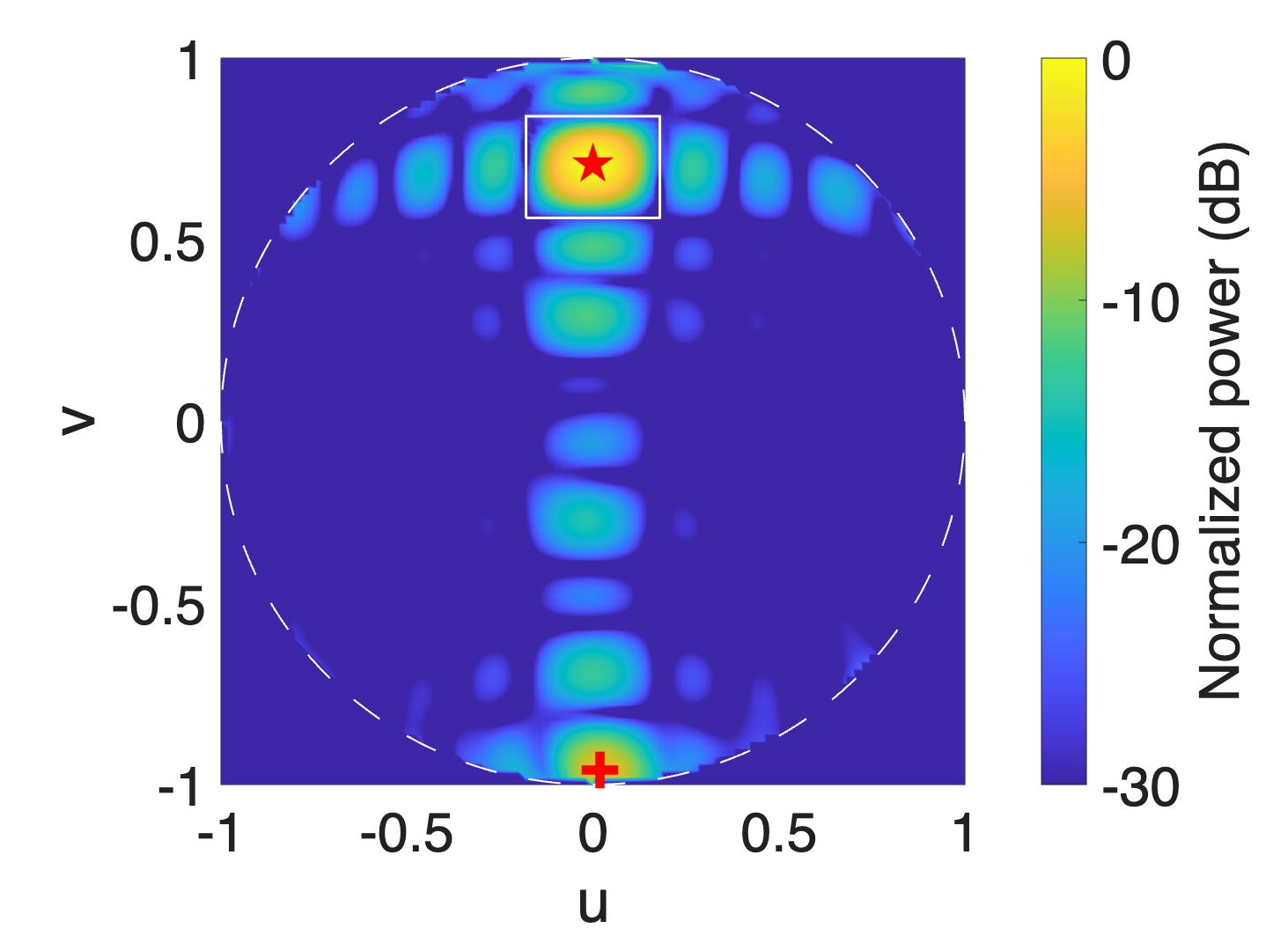}}
  
  \caption{Beampattern on the $u$-$v$ plane after position optimization, with the MF weights in \eqref{eq:matched_filter}, for a representative realization (the trial whose PSLLs are closest to the averages in Table \ref{tab:Result_PosOpt}). Power is normalized by the MF target-direction gain and expressed in dB. The red star marks the target direction, the red cross the peak sidelobe, and the white rectangle the main-lobe region $\Omega_{\text{ML}}$.}
  \label{fig:Result_PosOpt_Plot}
\end{figure*}


In all three architectures (rotating, sliding, and elevating subarrays), the half-wavelength sparsity condition is imposed
at the subarray level: within each tile the element spacing is fixed at
$d > \lambda/2$, whereas the spacing between elements belonging to different tiles
varies with the subarray motion and is not constrained in this work. 
Under these settings, position optimization is performed following Algorithm \ref{alg:ga}. Fig. \ref{fig:Result_PosOpt_Plot} shows the beampattern on the $u$-$v$ plane of each optimized array with the matched-filter weights in \eqref{eq:matched_filter}. Compared with the initial beampattern in Fig. \ref{fig:Result_UPA_Plot}, the GL is attenuated in all three cases. Nonetheless, the GL is not fully removed, and high sidelobes remain in the sidelobe region. The first stage minimizes the aggregate sidelobe power and does not directly control the peak sidelobe. The residual sidelobes are suppressed by the beamforming weight optimization in the second stage.

The GA optimization behavior is examined in Fig.~\ref{fig:GA_Convergence}, which shows the population-mean objective value $f(\boldsymbol{\xi})$ over 25 generations, averaged across 1000 independent runs. The objective decreases with the generation index in all three architectures. Most of the decrease over 25 generations occurs within the first 10 generations. Beyond the 10th generation, the objective continues to decrease at a lower rate. The generation budget is therefore set to $G_{\max}=10$.

In Fig.~\ref{fig:GA_Convergence}, the objective of the rotating case saturates earlier than those of the sliding and elevating cases and converges to the highest value at the 25th generation. This occurs because each subarray is rotated about its own center. Sliding and elevating move the subarray phase centers, so the relative phases between subarrays can be tuned to break the periodicity of the subarray lattice.
Rotation leaves the subarray pattern's shape unchanged but rotates it, so that its grating lobe moves along a circle around the main lobe, while the centers remain on the periodic lattice.
Part of the sidelobe energy, namely the part tied to this fixed center lattice, is therefore unaffected by the rotation angles.
In addition, the angles must be large enough to push the subarray grating lobe out of the visible region.
Rotation thus spreads the grating-lobe energy over several directions and lowers its peak, but it cannot reduce the aggregate sidelobe power as far as translation can, so the objective converges
to a higher level. 
In summary, rotation redistributes the GL energy while the subarray centers remain on the periodic lattice, whereas sliding and elevating move the subarray centers off this lattice and reduce the aggregate sidelobe power further.

\begin{table}
    \centering
    \caption{Normalized Power after Position Optimization}
    \label{tab:Result_PosOpt}
    \begin{tabular}{c|c|c|c|c}
        \toprule
                     & Benchmark  & Rotating    & Sliding     & Elevating \\
        \midrule
        Target Direction & $0.00$~dB  & $0.00$~dB   & $0.00$~dB   & $0.00$~dB \\
        Peak Sidelobe          & $0.00$~dB & $-10.35$~dB & $-6.88$~dB  & $-5.97$~dB \\
        \bottomrule
    \end{tabular}
\end{table}

\begin{table}
    \centering
    \caption{HPBW after Position Optimization}
    \label{tab:HPBW_PosOpt}
    \begin{tabular}{c|c|c|c|c}
        \toprule
                    & Benchmark    & Rotating          & Sliding           & Elevating \\
        \midrule
        Elevation   & $13.48\degree$    & $13.48\degree$    & $14.06\degree$    & $10.78\degree$ \\
        Azimuth     & $13.38\degree$    & $13.46\degree$    & $13.64\degree$    & $13.43\degree$ \\
        \bottomrule
    \end{tabular}
\end{table}


To further investigate the performance of the three architectures with position optimization, additional simulations were conducted in Tables~\ref{tab:Result_PosOpt} and~\ref{tab:HPBW_PosOpt}. 
Table~\ref{tab:Result_PosOpt} lists the average normalized power at the target direction and at the peak sidelobe with the matched-filter weights in \eqref{eq:matched_filter}, while Table~\ref{tab:HPBW_PosOpt} lists the average HPBW in the elevation and azimuth cuts. 
The HPBW was measured as the angular width between the two $-3$~dB crossings on the elevation ($\theta$) and azimuth ($\phi$) cuts through the main-beam peak, interpolated from the discretized $u$-$v$ beampattern.
The normalized peak-sidelobe power values were averaged in the linear-power domain and subsequently converted to dB, while the HPBW was directly averaged in degrees. 

As shown in Table \ref{tab:Result_PosOpt}, the rotating, sliding, and elevating methods attenuate the GL even though each subarray retains an inter-element spacing of $d=0.6\lambda$, i.e., every tile by itself remains a sparse aperture. 
The PSLL of the initial UPA is $0.00$~dB. After position optimization, the PSLL is $-10.35$, $-6.88$, and $-5.97$~dB for the rotating, sliding, and elevating architectures, respectively. Under the considered simulation settings, minimizing the aggregate sidelobe power also reduces the PSLL. 

At $G_{\max}=10$, the rotating and elevating architectures reach a similar population-mean aggregate sidelobe power in Fig.~\ref{fig:GA_Convergence}, whereas the PSLL of the rotating architecture is $4.38$~dB lower in Table~\ref{tab:Result_PosOpt}.  
This is because, rotating each subarray by a different angle moves the subarray GLs to different directions, which lowers the peak sidelobe without a comparable reduction in the aggregate sidelobe power.
In the sliding and elevating architectures, the subarray GLs stay in one direction and only their relative phases change, so a reduced lobe remains in this direction, as marked in Fig.~\ref{fig:Result_Slidng_PosOpt_Plot} and Fig.~\ref{fig:Result_Elevation_PosOpt_Plot}.
This performance ranking is preserved regardless of $G_{\max}$ value.
In Table~\ref{tab:HPBW_PosOpt}, the rotating architecture changes the HPBW of the initial UPA by at most $0.08^\circ$.
The sliding architecture increases the elevation and azimuth HPBWs by $0.58^\circ$ and $0.26^\circ$, respectively, and the elevating architecture reduces the elevation HPBW from $13.48^\circ$ to $10.78^\circ$ with a $0.05^\circ$ change in azimuth.
The latter agrees with the three-dimensional array model of \cite{zao2009three}, in which a nonzero $z$-axis spacing narrows the main lobe in the elevation direction with little effect on the azimuth direction.

\subsection{Weight Optimization}

In the second stage, the array geometry is fixed to $\mathbf{P}_{\text{opt}}$ obtained from the position optimization, and the beamforming weights are optimized to minimize the PSLL in \eqref{eq:psl_def}. Since the first stage does not directly control the PSLL, this stage suppresses the residual sidelobes that remain in Fig.~\ref{fig:Result_PosOpt_Plot}.

\begin{figure*}[t]
  \centering
  \subfigure[Rotating subarray architecture]{\label{fig:Result_Rotation_WgtOpt_Plot}\includegraphics[width=0.32\textwidth]{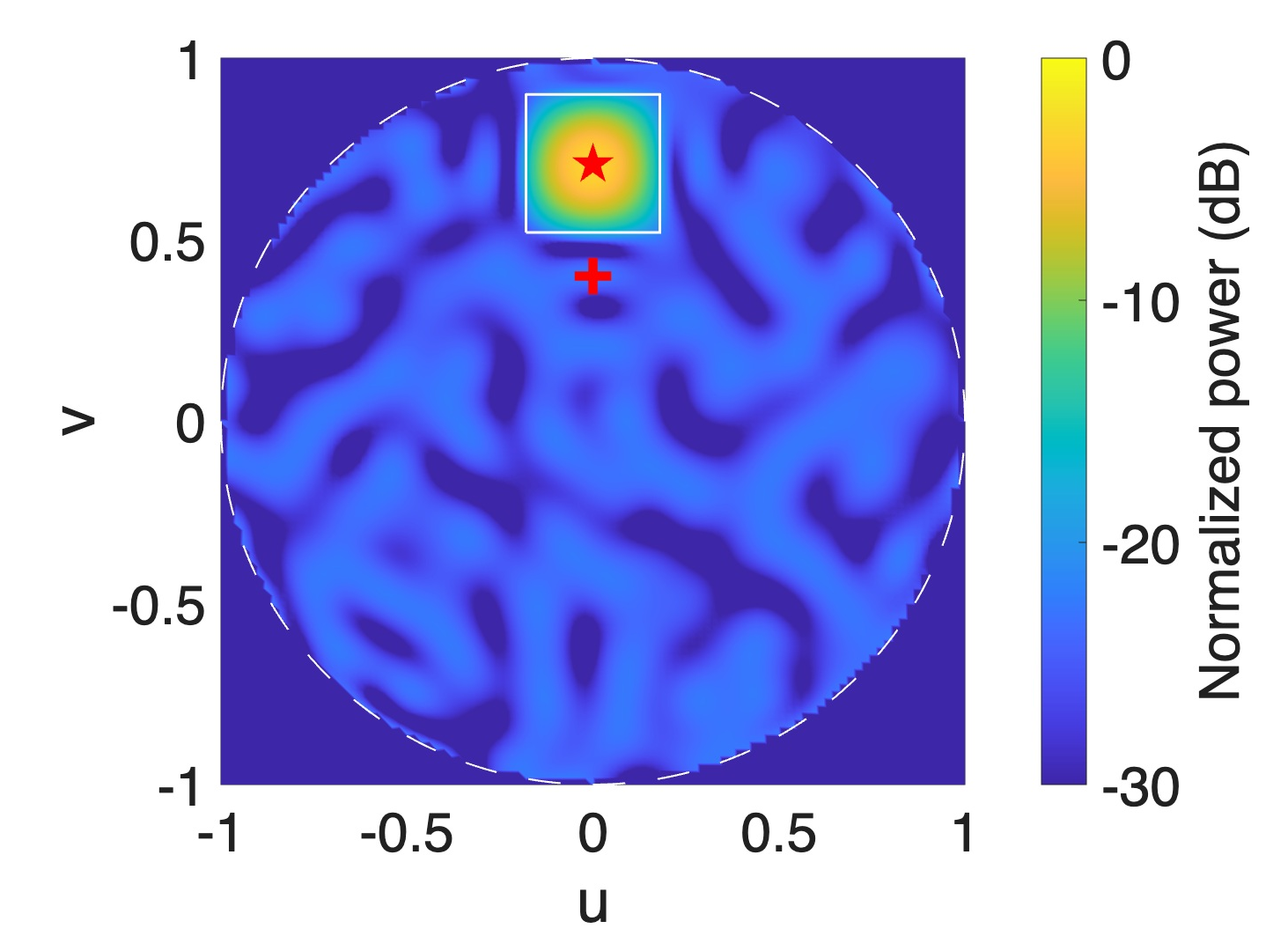}}
  \hfill
  \subfigure[Sliding subarray architecture]{\label{fig:Result_Slidng_WgtOpt_Plot}\includegraphics[width=0.32\textwidth]{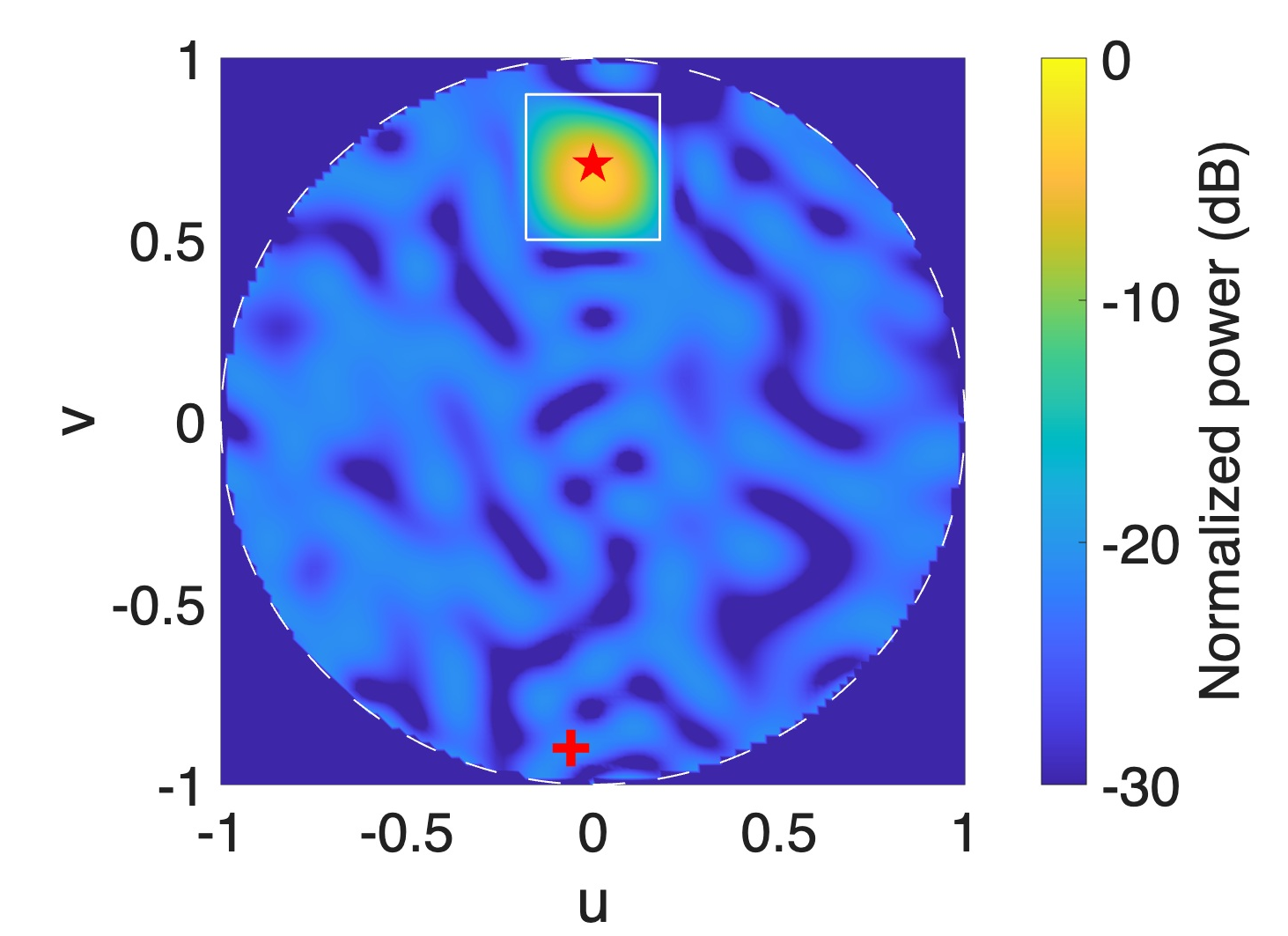}}
  \hfill
  \subfigure[Elevating subarray architecture]{\label{fig:Result_Elevation_WgtOpt_Plot}\includegraphics[width=0.32\textwidth]{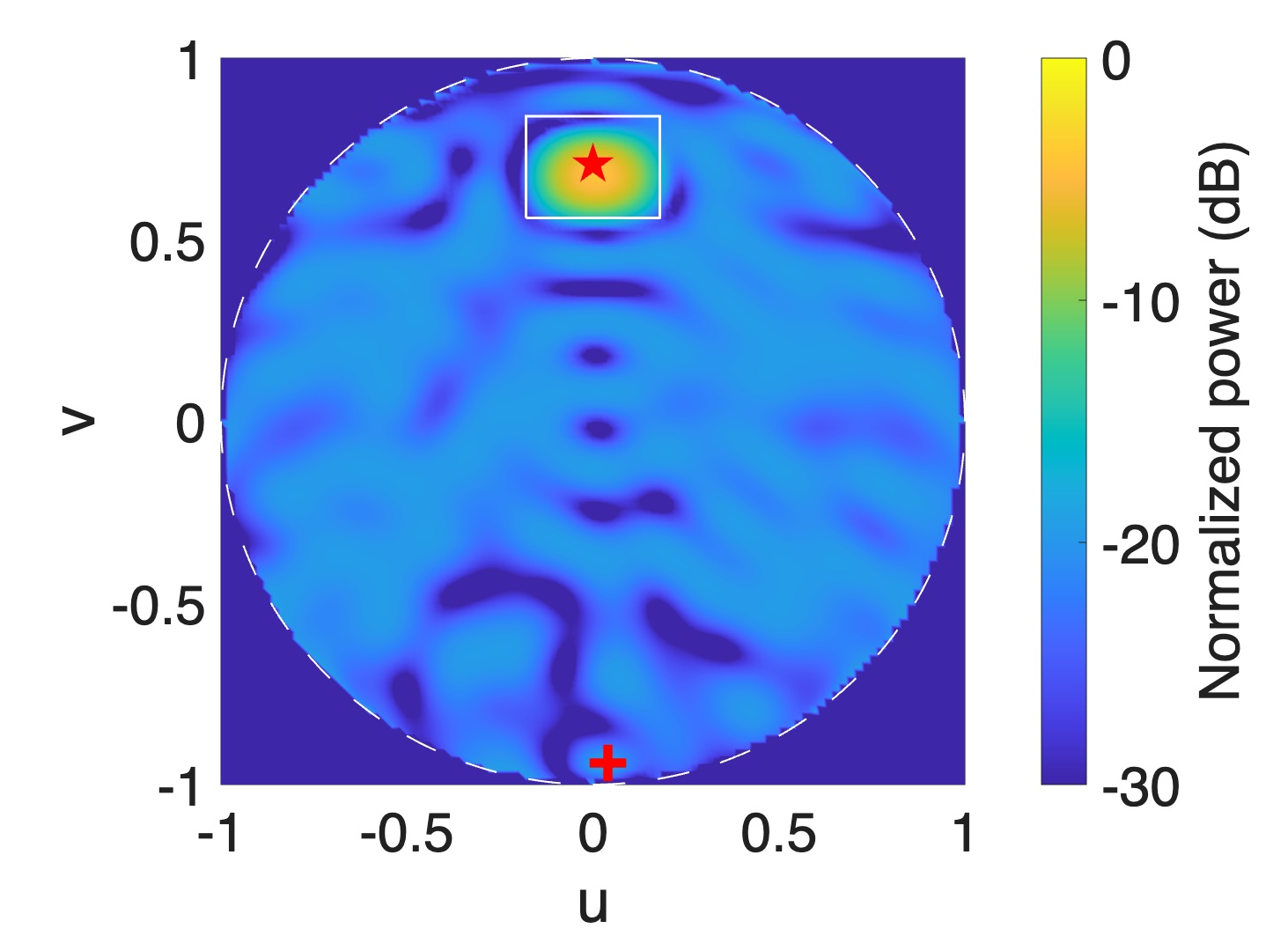}}
  
  \caption{Beampattern on the $u$-$v$ plane after weight optimization, for the same realization as in Fig. \ref{fig:Result_PosOpt_Plot}, with the same normalization: 0 dB is the MF target-direction gain under equal transmit power, so the main-lobe level shows the target-direction gain loss directly. Power is normalized by the MF target-direction gain and expressed in dB. The optimized beampattern exhibits multiple sidelobe peaks at similar levels, and the red cross marks one of the peak sidelobes.}
  \label{fig:Result_WgtOpt_Plot}
\end{figure*}

Because position optimization changes the main-lobe width, as shown in Table~\ref{tab:HPBW_PosOpt}, the main-lobe region $\Omega_{\text{ML}}$ is redefined before the weight optimization. As in the first stage, $\Omega_{\text{ML}}$ is bounded by the first minima flanking the main lobe in the elevation and azimuth cuts, where the cuts are taken from the beampattern of the optimized array with the matched-filter weights in \eqref{eq:matched_filter}. The redefined regions are marked by the white rectangles in Fig.~\ref{fig:Result_PosOpt_Plot}, each of which contains the main lobe of the corresponding beampattern. With the redefined main-lobe region, the weight optimization problem \eqref{eq:weight_optimization} is solved in its SOCP form \eqref{eq:socp}, and the resulting beampatterns are shown in Fig.~\ref{fig:Result_WgtOpt_Plot}.

\begin{table}
    \centering
    \caption{Normalized Power after Weight Optimization}
    \label{tab:Result_WgtOpt}
    \begin{tabular}{c|c|c|c}
        \toprule
                     & Rotating    & Sliding     & Elevating \\
        \midrule
        Target Direction (vs. MF) & $-2.82$~dB  & $-3.95$~dB  & $-5.28$~dB \\
        Peak Sidelobe (vs. MF) & $-22.43$~dB & $-21.15$~dB & $-19.61$~dB \\
        Peak Sidelobe (vs. target) & $-19.59$~dB & $-16.95$~dB & $-14.26$~dB \\
        \bottomrule
    \end{tabular}
\end{table}

\begin{table}
    \centering
    \caption{HPBW after Weight Optimization}
    \label{tab:HPBW_WgtOpt}
    \begin{tabular}{c|c|c|c|c}
        \toprule
                    & Benchmark      & Rotating        & Sliding         & Elevating \\
        \midrule
        Elevation   & $13.48\degree$ & $15.58\degree$  & $14.50\degree$  & $11.09\degree$ \\
        Azimuth     & $13.38\degree$ & $15.14\degree$  & $16.33\degree$  & $15.80\degree$ \\
        \bottomrule
    \end{tabular}
\end{table}


Compared with Fig.~\ref{fig:Result_PosOpt_Plot}, the sidelobes in Fig.~\ref{fig:Result_WgtOpt_Plot} are suppressed over the entire sidelobe region. In particular, the concentrated lobe near the original GL direction is reduced to the level of the other sidelobes. This shows that the GL problem is largely resolved after the two stages. 
The average power levels and the average HPBWs after the two stages are reported in Tables~\ref{tab:Result_WgtOpt} and~\ref{tab:HPBW_WgtOpt}, respectively.
The three rows of Table~\ref{tab:Result_WgtOpt} report the target-direction gain relative to the MF reference, the peak sidelobe level relative to the MF reference, and the peak sidelobe level relative to the target direction.
As in Table~\ref{tab:Result_PosOpt}, each quantity was averaged in the linear-power domain before conversion to dB, so the third row is not exactly the difference between the first two.
The peak sidelobe level relative to the target direction is $0.00$~dB in the initial UPA, $-10.35$, $-6.88$, and $-5.97$~dB after position optimization, and $-19.59$, $-16.95$, and $-14.26$~dB after weight optimization for the rotating, sliding, and elevating architectures, respectively.
Weight optimization on the initial UPA cannot attenuate the GL, as explained in Section~\ref{subsec:gl_difficulty}, and position optimization alone leaves a residual lobe.
Hence, neither stage alone is sufficient, and the PSLL in Table~\ref{tab:Result_WgtOpt} is obtained only by combining the two, i.e., the position optimization that breaks the periodicity of the array and the weight optimization that minimizes the PSLL of the resulting geometry.

Table \ref{tab:Result_WgtOpt} shows that, compared with the results relative to the target direction was further reduced from -10.35, -6.88, and -5.97 dB to -19.59, -16.95, and -14.26 dB for the rotating, sliding, and elevating architectures, respectively.
It was also observed from Table \ref{tab:HPBW_WgtOpt} that the HPBW generally increased.
In general, PSLL and main lobe width are in a trade-off relationship \cite{panduro2006trade}, so an increase in beamwidth during the weight optimization process is difficult to avoid.
However, although the elevating method showed relatively lower performance than the other methods in terms of PSLL reduction, it was more effective in limiting the increase in elevation HPBW, and even after the HPBW increase caused by weight optimization, it still maintained a lower value than the benchmark.

The overall impact of the weight optimization on the array performance can be summarized as follows.

\textbf{Rotating subarray:}
The rotating subarray achieves the strongest peak sidelobe suppression, with a peak sidelobe gain of -22.43 dB relative to the matched-filter reference under equal total transmit power. The target-direction gain is -2.82 dB relative to the same reference.
This indicates that the weight optimization effectively redistributes the radiated power away from dominant sidelobe peaks with a 2.82 dB array-gain loss relative to the MF reference.
However, this improvement comes at the cost of main lobe broadening.
Therefore, the rotating subarray is the most advantageous choice when aggressive peak sidelobe suppression is the primary design objective, although this benefit is accompanied by a noticeable expansion of the main lobe.

\textbf{Sliding subarray:}
The sliding subarray also provides substantial peak sidelobe reduction, lowering the PSLL to -21.15 dB relative to the MF reference, with a target-direction gain loss of  3.95 dB.
In this sense, its sidelobe suppression capability is comparable to that of the rotating case.
Although the azimuth HPBW is slightly larger than that of the rotating case, the elevation HPBW remains smaller than in the rotating case.
This indicates that the sliding structure offers a different beamwidth trade-off while achieving a similar level of sidelobe suppression.
Accordingly, between the rotating and sliding subarrays, the more suitable choice may depend on the design priority.

\textbf{Elevating subarray:}
The elevating subarray exhibits a different trade-off from the other two methods.
Its PSLL is reduced to -19.61 dB relative to the MF reference, with a target-direction gain loss of 5.28 dB. It is still a significant improvement over the benchmark but less pronounced than those of the rotating and sliding cases.
On the other hand, this structure shows the most favorable elevation-beam behavior.
Even after weight optimization, the elevation HPBW is 11.09°, which remains narrower than the benchmark value of 13.48°.
Therefore, the elevating subarray is particularly attractive when maintaining a narrow elevation beam is more important than achieving the absolute minimum PSLL.

In the sliding and elevating configurations, the subarray shape is preserved, so the array factor factorizes as $\mathrm{AF} = \mathrm{SF}\cdot \mathrm{CF}$, where $\mathrm{SF}$ is the single-subarray factor and $\mathrm{CF}$ is the array factor of the subarray centers.
Since $\mathrm{SF}$ is invariant to the displacement and has dense nulls over most of the visible region, it acts as a fixed mask that suppresses CF almost everywhere, resulting in a low integrated sidelobe power.
However, $\mathrm{SF}$ is maximal in the grating-lobe direction, and $\mathrm{CF}$, formed by only nine phase centers, cannot suppress the entire grating-lobe region, which limits the PSLL.
In the rotating configuration, the $\mathrm{SF}$s differ among subarrays and the factorization no longer holds.
The subarray centers remain periodic, so lattice lobes previously cancelled by the SF nulls reappear and increase the integrated sidelobe power.
On the other hand, the grating lobes of the individual subarrays are moved to different locations and no longer add coherently, distributing the sidelobe energy over several lower lobes and yielding the lowest PSLL.

\subsection{Steering Angle Sweep}
These results confirm that the proposed two-stage algorithm can effectively prevent GL formation even in arrays composed of subarrays spaced at intervals that would otherwise induce GLs.
However, this does not guarantee that the two-stage algorithm can mitigate the GL for every target direction.
To verify the generality of the proposed approach, simulations were further conducted to examine whether GL suppression can also be achieved at other target directions.
For a UPA with $d=0.6\lambda$ inter-element spacing, the azimuth intervals in which GL appears at an elevation angle of $45\degree$ can be obtained from
\begin{align}
\begin{aligned}
\left(\sin 45^\circ \cos\phi + m\frac{\lambda}{d}\right)^2
+\left(\sin 45^\circ \sin\phi + n\frac{\lambda}{d}\right)^2
\le 1, \\
\qquad (m,n)\in\mathbb{Z}^2,\ (m,n)\neq(0,0).
\nonumber
\end{aligned}
\end{align}

The azimuth ranges satisfying this condition are [$-14.90\degree,14.90\degree$], [$75.10\degree,104.90\degree$], [$165.10\degree,194.90\degree$], [$255.10\degree,284.90\degree$].
Since the array used in the simulation is invariant under a $90\degree$ rotation from its initial state, it is sufficient to consider only one of the four angular ranges.
Hence, showing that GL reduction is achievable in one selected range implies that it can also be achieved in the remaining ranges.
To evaluate GL suppression performance across the selected azimuth range, the target azimuth was sampled at $5^\circ$ intervals as $\phi_0 \in \left\{80^\circ,85^\circ,90^\circ,95^\circ,100^\circ\right\}$, which lie within the GL-bearing interval [$75.10\degree,104.90\degree$].

\begin{figure}[!t]
  \centering
  \subfigure[]{\label{fig:PSLLvsAzi}\includegraphics[width=0.75\columnwidth]{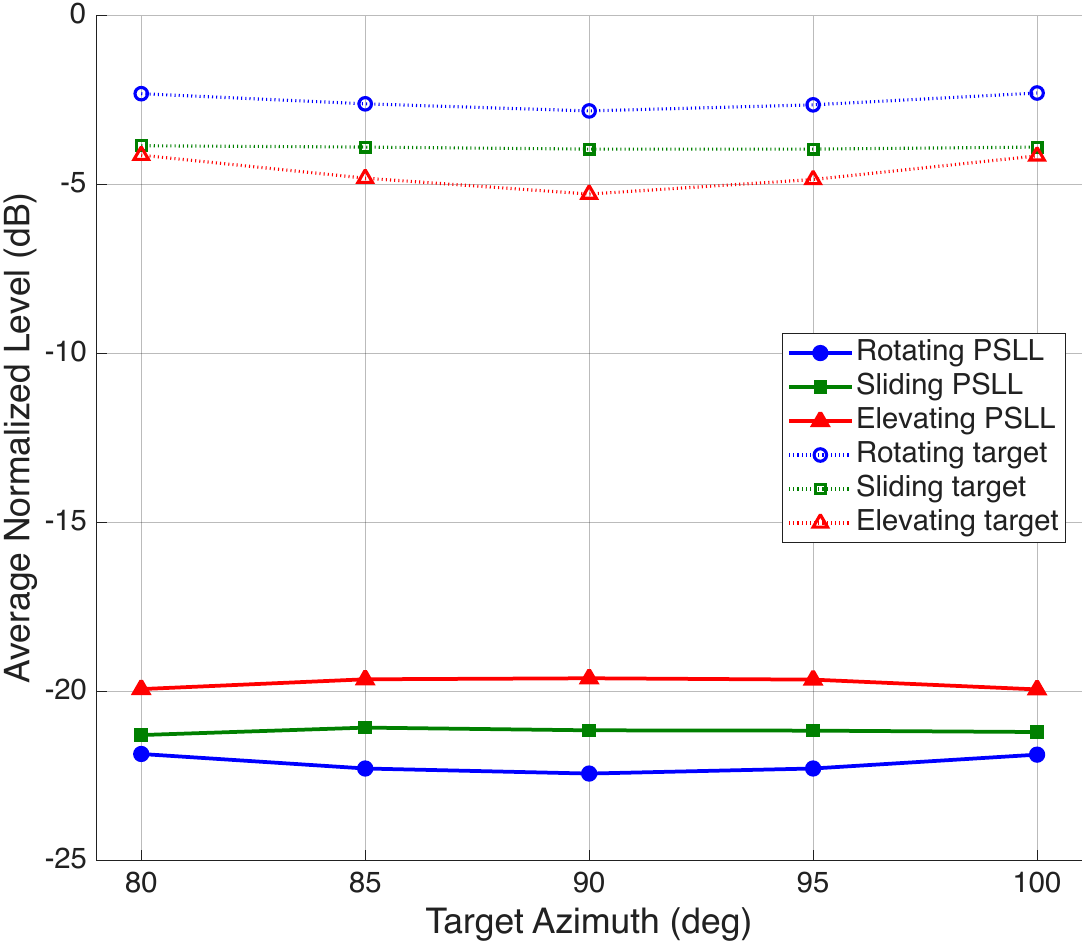}}
  \vfill
  \subfigure[]{\label{fig:HPBWvsAzi}\includegraphics[width=0.75\columnwidth]{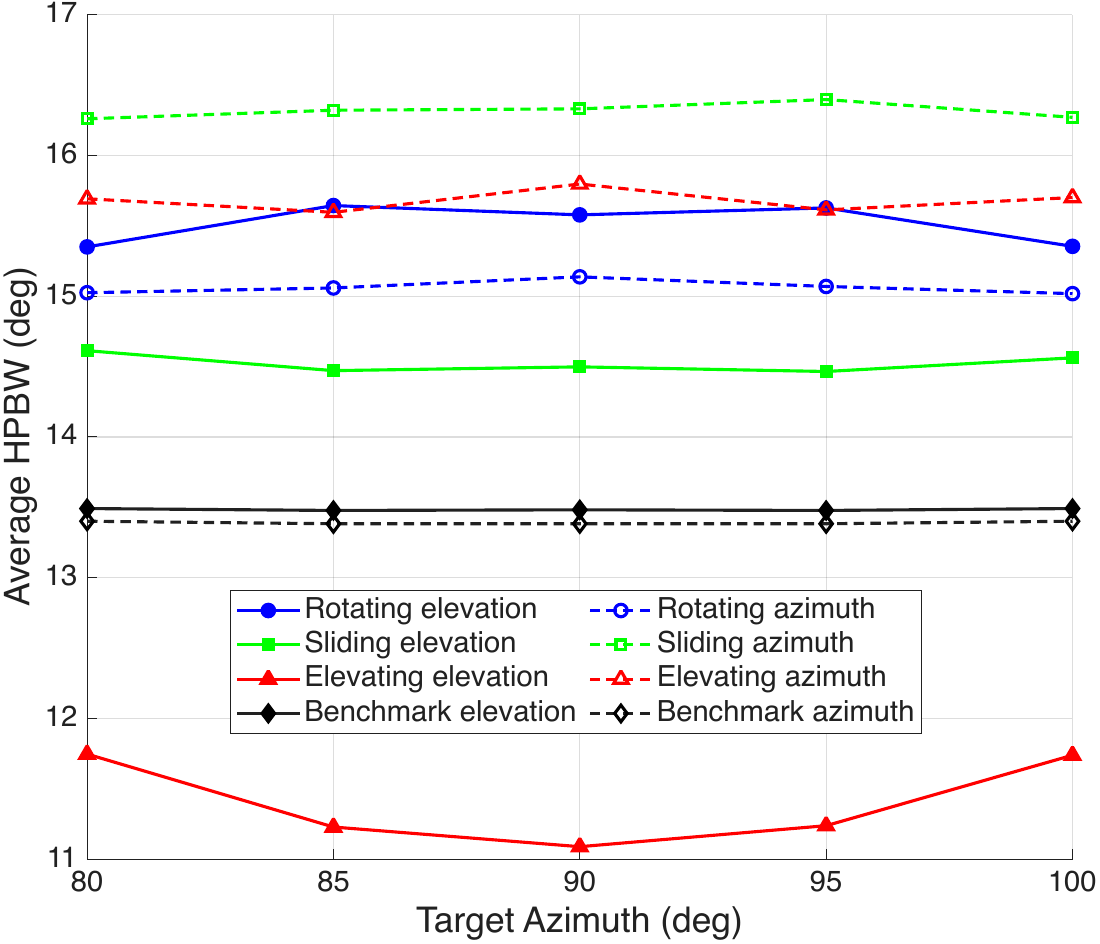}}
  \caption{Performance versus the target azimuth angle \(\phi_0\) with \(\theta_0=45^\circ\). (a) Average target-direction and peak sidelobe gains relative to the matched-filter reference under equal total transmit power. (b) Average value of elevation and azimuth HPBWs.}
  \label{fig:azimuth_sweep}
\end{figure}

The proposed two-stage algorithm was applied at each azimuth angle and the resulting PSLL and beamwidth were averaged. The averaged outcome is presented in Fig. \ref{fig:azimuth_sweep}. All three architectures achieve substantial reductions in peak sidelobe gain relative to the matched-filter reference across the investigated azimuth angles under equal total transmit power as shown in Fig. \ref{fig:PSLLvsAzi}.

The elevation intervals in which GL appears at an azimuth angle $90\degree$ can be obtained from

\begin{align}
\begin{aligned}
\left(\sin \theta \cos 90^\circ + m\frac{\lambda}{d}\right)^2
+\left(\sin \theta \sin 90^\circ + n\frac{\lambda}{d}\right)^2
\le 1, \\
\qquad (m,n)\in\mathbb{Z}^2,\ (m,n)\neq(0,0).
\nonumber
\end{aligned}
\end{align}

The elevation ranges satisfying this condition are [$41.81\degree,90\degree$].
For the elevation sweep, the target elevation was sampled at $5^\circ$ intervals as $\theta_0\in\{45^\circ,50^\circ,\ldots,90^\circ\}$, within the GL-bearing interval $[41.81^\circ,90^\circ]$.

\begin{figure}[!t]
  \centering
  \subfigure[]{\label{fig:PSLLvsEle}\includegraphics[width=0.75\columnwidth]{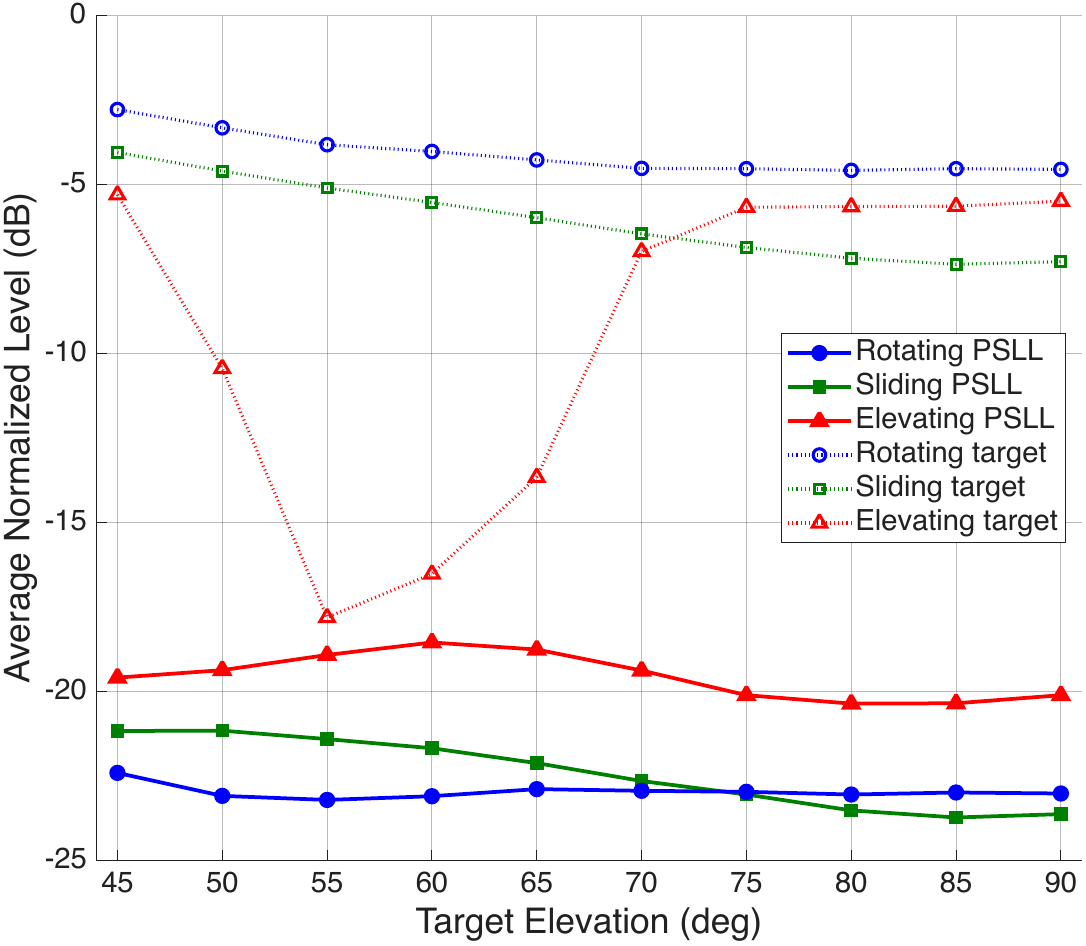}}
  \vfill
  \subfigure[]{\label{fig:HPBWvsEle}\includegraphics[width=0.75\columnwidth]{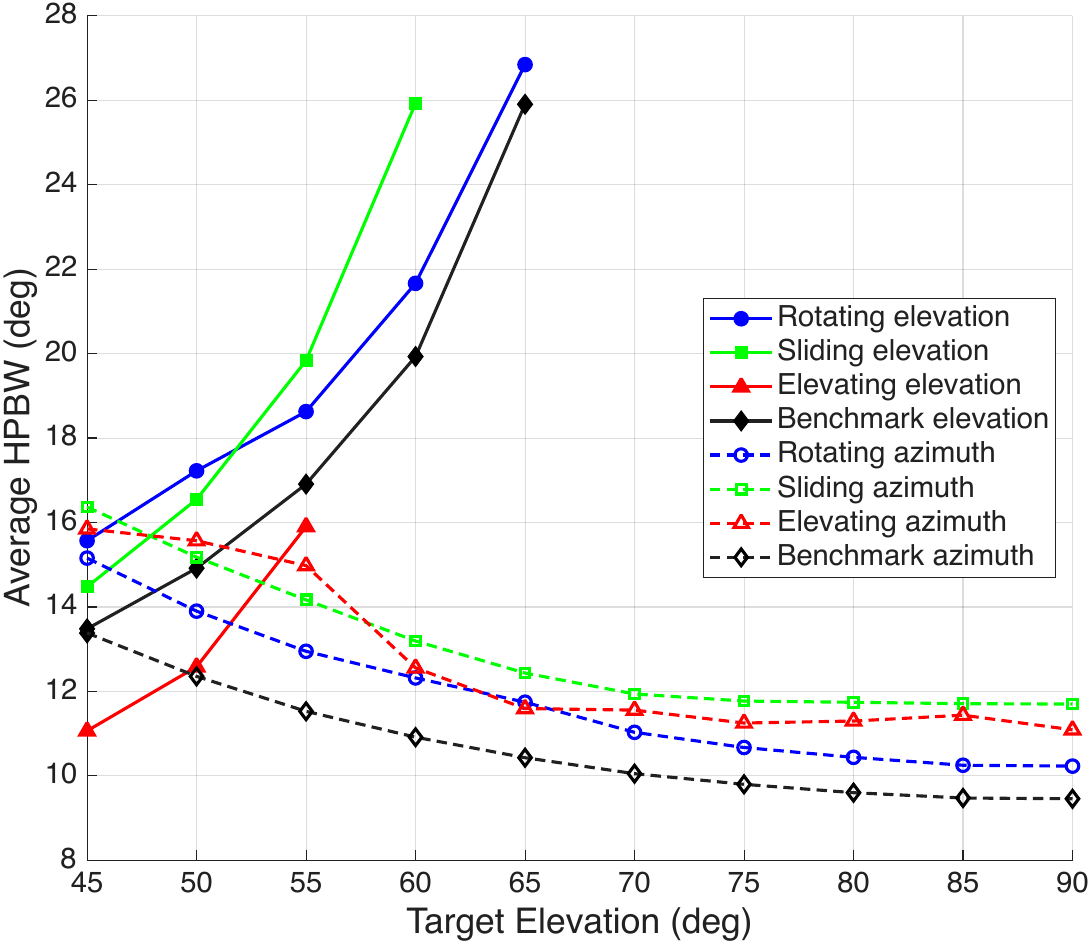}}
  \caption{Performance versus the target elevation angle \(\theta_0\) with \(\phi_0=90^\circ\). (a) Average target-direction and peak sidelobe gains relative to the matched-filter reference under equal total transmit power. (b) Average value of elevation and azimuth HPBWs.}
  \label{fig:elevation_sweep}
\end{figure}

According to Fig. \ref{fig:PSLLvsEle}, elevating was not effective in mitigating GL without an accompanying loss of main-lobe gain when $(\theta_0,\phi_0)=(55\degree,90\degree)$.
The peak sidelobe gain itself remains low, at -18.92 dB relative to the MF reference, but the target-direction gain simultaneously drops to -17.81 dB, leaving the peak sidelobe only 1.11 dB below the target-direction level. The sidelobe is thus not suppressed selectively; the entire pattern, main lobe included, is attenuated.

This is due to the difference in the cosine values of the target elevation and the elevation of the GL.
Elevating method mitigates GL only by changing the $z_n$ of \eqref{eq:array_factor}, and this change affects the AF through $\cos\theta$.
The elevation angle of GL is approximately $57.94\degree$, and the difference in the cosine terms is only 
$\cos55\degree-\cos57.94\degree\approx0.043$.
Therefore, the height-dependent phase variation, i.e., the product of the subarray elevation offset and the cosine-elevation term, is not sufficiently different between the main lobe and the GL.
As a result, the elevating subarray structure cannot introduce enough phase diversity to produce a significant array factor difference between the two directions.
The SOCP does not null the GL completely, but it is subject to the same trade-off: any weight vector that attenuates the GL direction necessarily attenuates the target direction by nearly the same amount, and the observed $17.81$ dB gain loss is consistent with this trade-off. The elevating architecture thus does not lose its ability to lower the sidelobe, but its ability to do so selectively. The same mechanism accounts for the degraded performance over $\theta_0\in[55\degree,65\degree]$.
The other methods, sliding and rotating were effective regardless of the elevation.

According to Fig. \ref{fig:HPBWvsAzi} and Fig. \ref{fig:HPBWvsEle}, the elevating architecture generally maintained a narrow elevation HPBW, except in angular regions where the beam moved outside the visible region or its main-lobe gain collapsed. As $\theta_0$ increases, the main beam broadens and its -3 dB point may exceed the physical range of $\theta \leq 90^\circ$, making the elevation HPBW undefined. Therefore, points for which more than $10\%$ of the trials exhibited no valid -3 dB crossing were omitted. Similarly, all three methods showed a slight widening of the azimuth HPBW compared with the benchmark.

In addition to the three subarray architectures considered in this work, various other subarray position optimization strategies can be envisioned. However, except for tilting operations, in which subarrays are inclined with respect to the aperture plane, most subarray positioning mechanisms can be implemented as combinations of the rotating, sliding, and elevating motions. Therefore, the proposed two-stage algorithm is expected to remain effective when applied to such hybrid subarray architectures.

\section{Conclusion}

This paper presents a two-stage algorithm for mitigating GLs in sparse movable-subarray architectures. We split the joint optimization over element positions and beamforming weights into a position-design stage and a weight-design stage. In the first stage, a GA optimized the position parameters of the rotating, sliding, and elevating subarrays to minimize the aggregate sidelobe power under matched-filter beamforming. In the second stage, with the geometry fixed, the beamforming weights were obtained by solving a convex PSLL minimization problem.

Simulation results with $3\times3$ subarrays of $0.6\lambda$ inter-element spacing showed that all three architectures mitigated GLs under collision-avoidance and maximum-displacement constraints. The rotating architecture achieved the lowest PSLL with the smallest target-direction gain loss, and the sliding architecture provided intermediate performance.
The elevating architecture preserved a narrower elevation beamwidth, but its sidelobe suppression degraded in certain elevation ranges.
The GL suppression was achieved by rearranging rigid sparse tiles, each retaining its $0.6\lambda$ lattice, without densifying the aperture or adding antenna elements.
Future work includes hybrid architectures that combine rotating, sliding, and elevating motions.


\bibliographystyle{IEEEtran}
\bibliography{grating_lobe_mitigation}

@INPROCEEDINGS{zao2009three,
  author={Zhao, Yan-Qiu and Peng, Zong},
  booktitle={2009 3rd IEEE International Symposium on Microwave, Antenna, Propagation and EMC Technologies for Wireless Communications}, 
  title={Three-dimensional phased array antenna analysis and simulation}, 
  year={2009},
  volume={},
  number={},
  pages={538-542},
  doi={10.1109/MAPE.2009.5355592}}

@book{boyd2004convex,
  title={Convex optimization},
  author={Boyd, Stephen and Vandenberghe, Lieven},
  year={2004},
  publisher={Cambridge university press}
}

@article{nianzu:arxiv:25,
  author  = {Nianzu Li and Peiran Wu and Lipeng Zhu and Weidong Mei and Boyu Ning and Derrick Wing Kwan Ng},
  title   = {Sum-Rate Maximization for Movable-Antenna Array Enhanced Downlink {NOMA} Systems},
  journal = {arXiv preprint},
  volume  = {},
  pages   = {},
  year    = {2025},
  note    = {arXiv:2507.15555}}

@ARTICLE{le:twc:24,
  author={Le, Tuan Anh and Yang, Xin-She},
  journal = {IEEE Trans. Wireless Commun.}, 
  title={Generalized Firefly Algorithm for Optimal Transmit Beamforming}, 
  year={2024},
  volume={23},
  number={6},
  pages={5863-5877},
  doi={10.1109/TWC.2023.3328713}}

@misc{cvx,
  author = {M. Grant and S. Boyd},
  title  = {{CVX}: Matlab software for disciplined convex programming,
            version 2.1},
  year   = {2014},
  howpublished = {\url{http://cvxr.com/cvx}}
}

@article{Zhu2024_MA_Modeling,
  author  = {L. Zhu and W. Ma and R. Zhang},
  title   = {Modeling and performance analysis for movable antenna enabled wireless communications},
  journal = {IEEE Trans. Wireless Commun.},
  volume  = {23},
  pages   = {6234--6250},
  year    = {2024},
}

@article{Ma2024_MA_MIMO,
  author  = {W. Ma and L. Zhu and R. Zhang},
  title   = {{MIMO} capacity characterization for movable antenna systems},
  journal = {IEEE Trans. Wireless Commun.},
  volume  = {23},
  pages   = {3392--3407},
  year    = {2024},
}

@article{Zhu2024_MA_Multiuser,
  author  = {L. Zhu and W. Ma and B. Ning and R. Zhang},
  title   = {Movable-antenna enhanced multiuser communication via antenna position optimization},
  journal = {IEEE Trans. Wireless Commun.},
  volume  = {23},
  number  = {7},
  pages   = {7214--7229},
  year    = {2024},
}

@article{Zhu2024_MA_Architectures,
  author  = {L. Zhu and W. Ma and B. Ning and others},
  title   = {Movable antenna-enhanced wireless communications: General architectures and implementation methods},
  journal = {arXiv preprint arXiv:2407.15448},
  year    = {2024},
}

@article{Hu2024_MA_Security,
  author  = {G. Hu and Q. Wu and K. Xu and J. Si and N. Al-Dhahir},
  title   = {Secure wireless communication via movable-antenna array},
  journal = {IEEE Signal Process. Lett.},
  volume  = {31},
  pages   = {516--520},
  year    = {2024},
}

@article{Zhu2023_MA_NullSteering,
  author  = {L. Zhu and W. Ma and B. Ning and R. Zhang},
  title   = {Movable-antenna array enhanced beamforming: Achieving full array gain with null steering},
  journal = {IEEE Commun. Lett.},
  volume  = {27},
  number  = {12},
  pages   = {3340--3344},
  year    = {2023},
}

@article{Zhu2025_CLMA,
  author  = {L. Zhu and H. Sun and W. Ma and Z. Xiao and R. Zhang},
  title   = {Multiuser communications aided by cross-linked movable antenna array: Architecture and optimization},
  journal = {IEEE Trans. Wireless Commun.},
  year    = {2025},
  note    = {early access},
}

@article{Wu2024_SparseReview,
  author  = {P. Wu and Y.-H. Liu and Z.-Q. Zhao and Q.-H. Liu},
  title   = {Sparse antenna array design methodologies: A review},
  journal = {J. Electron. Sci. Technol.},
  volume  = {22},
  number  = {3},
  pages   = {100276},
  year    = {2024},
  doi     = {10.1016/j.jnlest.2024.100276},
}

@book{Mailloux2005,
  author    = {R. J. Mailloux},
  title     = {Phased Array Antenna Handbook},
  edition   = {2nd},
  publisher = {Artech House},
  year      = {2005},
}

@article{Yan1997_GA_Array,
  author  = {K.-K. Yan and Y. Lu},
  title   = {Sidelobe reduction in array-pattern synthesis using genetic algorithm},
  journal = {IEEE Trans. Antennas Propag.},
  volume  = {45},
  number  = {7},
  pages   = {1117--1122},
  year    = {1997},
}

@article{Boeringer2004_PSO_GA,
  author  = {D. W. Boeringer and D. H. Werner},
  title   = {Particle swarm optimization versus genetic algorithms for phased array synthesis},
  journal = {IEEE Trans. Antennas Propag.},
  volume  = {52},
  number  = {3},
  pages   = {771--779},
  year    = {2004},
}

@article{Moffet1968_MRA,
  author  = {A. T. Moffet},
  title   = {Minimum-redundancy linear arrays},
  journal = {IEEE Trans. Antennas Propag.},
  volume  = {16},
  number  = {2},
  pages   = {172--175},
  year    = {1968},
}

@article{Murino1996_SA_Array,
  author  = {V. Murino and A. Trucco and C. S. Regazzoni},
  title   = {Synthesis of unequally spaced arrays by simulated annealing},
  journal = {IEEE Trans. Signal Process.},
  volume  = {44},
  number  = {1},
  pages   = {119--123},
  year    = {1996},
}

@article{Lebret1997,
  author  = {H. Lebret and S. Boyd},
  title   = {Antenna array pattern synthesis via convex optimization},
  journal = {IEEE Trans. Signal Process.},
  volume  = {45},
  number  = {3},
  pages   = {526--532},
  year    = {1997},
}

@article{Liu2003_SOCP_Beamforming,
  author  = {J. Liu and A. B. Gershman and Z.-Q. Luo and K. M. Wong},
  title   = {Adaptive beamforming with sidelobe control: A second-order cone programming approach},
  journal = {IEEE Signal Process. Lett.},
  volume  = {10},
  number  = {11},
  pages   = {331--334},
  year    = {2003},
}

@article{Wong2021_FAS,
  author  = {K.-K. Wong and A. Shojaeifard and K.-F. Tong and Y. Zhang},
  title   = {Fluid antenna systems},
  journal = {IEEE Trans. Wireless Commun.},
  volume  = {20},
  number  = {3},
  pages   = {1950--1962},
  year    = {2021},
}

@article{Wong2023_FAS_MAC,
  author  = {K.-K. Wong and K.-F. Tong and C.-B. Chae},
  title   = {Fluid antenna system---{Part II}: Research opportunities},
  journal = {IEEE Commun. Lett.},
  volume  = {27},
  number  = {8},
  pages   = {1924--1928},
  year    = {2023},
}

@manual{ITU_RR_Art21,
  author       = {{International Telecommunication Union}},
  title        = {Radio Regulations, Articles 21 and 22},
  year         = {2020},
  note         = {Edition of 2020},
  organization = {ITU},
  address      = {Geneva, Switzerland},
}

@book{Balanis2016,
  author    = {C. A. Balanis},
  title     = {Antenna Theory: {Analysis} and Design},
  edition   = {4th},
  publisher = {Wiley},
  year      = {2016},
}

@book{VanTrees2002,
  author    = {H. L. {Van Trees}},
  title     = {Optimum Array Processing},
  publisher = {Wiley},
  year      = {2002},
}

@article{Zhu2024_MA_Magazine,
  author  = {L. Zhu and W. Ma and R. Zhang},
  title   = {Movable antennas for wireless communication: {Opportunities} and challenges},
  journal = {IEEE Commun. Mag.},
  volume  = {62},
  number  = {6},
  pages   = {114--120},
  year    = {2024},
}

@article{Skolnik1964,
  author={Skolnik, M. and Sherman, J. and Ogg, F.},
  journal={IEEE Trans. Antennas Propag.}, 
  title={Statistically designed density-tapered arrays}, 
  year={1964},
  volume={12},
  number={4},
  pages={408-417},
  doi={10.1109/TAP.1964.1138239}}

@article{Haupt1994,
  author  = {R. L. Haupt},
  title   = {Thinned arrays using genetic algorithms},
  journal = {IEEE Trans. Antennas Propag.},
  volume  = {42},
  number  = {7},
  pages   = {993--999},
  year    = {1994},
}

@article{Oliveri2011_CS_Array,
  author  = {G. Oliveri and A. Massa},
  title   = {Bayesian compressive sampling for pattern synthesis with maximally sparse non-uniform linear arrays},
  journal = {IEEE Trans. Antennas Propag.},
  volume  = {59},
  number  = {2},
  pages   = {467--481},
  year    = {2011},
}

@article{Pal2010_NestedArray,
  author  = {P. Pal and P. P. Vaidyanathan},
  title   = {Nested arrays: A novel approach to array processing with enhanced degrees of freedom},
  journal = {IEEE Trans. Signal Process.},
  volume  = {58},
  number  = {8},
  pages   = {4167--4181},
  year    = {2010},
}

@article{Vaidyanathan2011_Coprime,
  author  = {P. P. Vaidyanathan and P. Pal},
  title   = {Sparse sensing with co-prime samplers and arrays},
  journal = {IEEE Trans. Signal Process.},
  volume  = {59},
  number  = {2},
  pages   = {573--586},
  year    = {2011},
}

@article{Zhang2023_RobustSOCP,
  author  = {Y. Zhang and J. Liu and S. Wang},
  title   = {Robust low-sidelobe transmit beamforming under peak-to-average-power ratio constraint},
  journal = {Sensors},
  volume  = {23},
  number  = {9},
  pages   = {4468},
  year    = {2023},
}

@article{Wang2003_SDP,
  author  = {F. Wang and V. Balakrishnan and P. Y. Zhou and J. J. Chen and R. Yang and C. Frank},
  title   = {Optimal array pattern synthesis using semidefinite programming},
  journal = {IEEE Trans. Signal Process.},
  volume  = {51},
  number  = {5},
  pages   = {1172--1183},
  year    = {2003},
}

@article{Wang2024_PhaseOnly_ADMM,
  author  = {M. Wang and X. Zhang and D. Lin},
  title   = {Array pattern synthesis with phase-only constraint based on scaled-{ADMM} algorithm},
  journal = {Digital Signal Processing},
  volume  = {153},
  pages   = {104640},
  year    = {2024},
}

@article{panduro2006trade,
  title={A trade-off curve computation for linear antenna arrays using an evolutionary multi-objective approach},
  author={Panduro, Marco A and Brizuela, Carlos A and Covarrubias, David and Lopez, Claudio},
  journal={Soft Computing},
  volume={10},
  number={2},
  pages={125--131},
  year={2006},
  publisher={Springer}
}
\end{document}